\pdfoutput=1
\documentclass[journal]{IEEEtran}

\usepackage{amsmath,amssymb,amsthm}
\usepackage{booktabs}
\usepackage{graphicx}
\usepackage{microtype}
\usepackage{orcidlink}
\usepackage{xcolor}
\usepackage{hyperref}

\hypersetup{
  colorlinks=true,
  linkcolor=blue!60!black,
  citecolor=blue!60!black,
  urlcolor=blue!60!black
}

\newtheorem{theorem}{Theorem}
\newtheorem{proposition}{Proposition}

\AtBeginDocument{\setlength{\abovedisplayskip}{5pt plus 1pt minus 1pt}\setlength{\belowdisplayskip}{5pt plus 1pt minus 1pt}}

\newcommand{\SigmaOneC}{3.7306}
\newcommand{\SigmaTwoC}{7.4613}
\newcommand{\EpsReplaceIdealAtOneC}{2.155}
\newcommand{\GpuVramGb}{50.7}
\newcommand{\CoreARBFOtherMean}{0.000}
\newcommand{\CoreARBFOtherStd}{0.000}

\newcommand{\CoreARBFRHidMean}{0.000}
\newcommand{\CoreARBFRHidStd}{0.000}

\newcommand{\CoreARBFEpsOneC}{1.000}

\newcommand{\CoreARFPRowOtherMean}{0.000}
\newcommand{\CoreARFPRowOtherStd}{0.000}

\newcommand{\CoreARFPRowRHidMean}{0.000}
\newcommand{\CoreARFPRowRHidStd}{0.000}

\newcommand{\CoreARFPRowEpsOneC}{1.000}

\newcommand{\CoreARNVBlkOtherMean}{0.000}
\newcommand{\CoreARNVBlkOtherStd}{0.000}

\newcommand{\CoreARNVBlkRHidMean}{0.000}
\newcommand{\CoreARNVBlkRHidStd}{0.000}

\newcommand{\CoreARNVBlkEpsOneC}{1.000}

\newcommand{\CoreARFPCurrOtherMean}{0.228}
\newcommand{\CoreARFPCurrOtherStd}{0.014}
\newcommand{\CoreARFPCurrOtherMaxMean}{0.044}
\newcommand{\CoreARFPCurrOtherLOneMean}{1.268}

\newcommand{\CoreARFPCurrRHidMean}{0.000}
\newcommand{\CoreARFPCurrRHidStd}{0.000}

\newcommand{\CoreARFPCurrEpsOneC}{1.028}

\newcommand{\CoreARNVCurrOtherMean}{0.534}
\newcommand{\CoreARNVCurrOtherStd}{0.019}
\newcommand{\CoreARNVCurrOtherMaxMean}{0.113}
\newcommand{\CoreARNVCurrOtherLOneMean}{2.958}

\newcommand{\CoreARNVCurrRHidMean}{0.000}
\newcommand{\CoreARNVCurrRHidStd}{0.000}

\newcommand{\CoreARNVCurrEpsOneC}{1.148}

\newcommand{\CoreARFPDelSixteenOtherMean}{0.000}
\newcommand{\CoreARFPDelSixteenOtherStd}{0.000}

\newcommand{\CoreARFPDelSixteenRHidMean}{0.959}
\newcommand{\CoreARFPDelSixteenRHidStd}{0.023}

\newcommand{\CoreARFPDelSixteenEpsOneC}{1.432}

\newcommand{\CoreARFPDelOneTwoEightOtherMean}{0.000}
\newcommand{\CoreARFPDelOneTwoEightOtherStd}{0.000}

\newcommand{\CoreARFPDelOneTwoEightDeltaZeroMean}{1.000}
\newcommand{\CoreARFPDelOneTwoEightRHidMean}{2.773}
\newcommand{\CoreARFPDelOneTwoEightRHidStd}{0.135}

\newcommand{\CoreARFPDelOneTwoEightEpsOneC}{3.341}

\newcommand{\CoreARNVDelSixteenOtherMean}{0.000}
\newcommand{\CoreARNVDelSixteenOtherStd}{0.000}

\newcommand{\CoreARNVDelSixteenRHidMean}{2.199}
\newcommand{\CoreARNVDelSixteenRHidStd}{0.057}

\newcommand{\CoreARNVDelSixteenEpsOneC}{2.664}

\newcommand{\CoreARNVDelOneTwoEightOtherMean}{0.000}
\newcommand{\CoreARNVDelOneTwoEightOtherStd}{0.000}

\newcommand{\CoreARNVDelOneTwoEightRHidMean}{6.416}
\newcommand{\CoreARNVDelOneTwoEightRHidStd}{0.313}

\newcommand{\CoreARNVDelOneTwoEightEpsOneC}{8.439}

\newcommand{\CoreRepBFOtherMean}{0.000}
\newcommand{\CoreRepBFOtherStd}{0.000}

\newcommand{\CoreRepBFRHidMean}{0.000}
\newcommand{\CoreRepBFRHidStd}{0.000}

\newcommand{\CoreRepBFEpsTwoC}{0.466}

\newcommand{\CoreRepFPRowOtherMean}{0.000}
\newcommand{\CoreRepFPRowOtherStd}{0.000}

\newcommand{\CoreRepFPRowRHidMean}{0.000}
\newcommand{\CoreRepFPRowRHidStd}{0.000}

\newcommand{\CoreRepFPRowEpsTwoC}{0.466}

\newcommand{\CoreRepNVBlkOtherMean}{0.000}
\newcommand{\CoreRepNVBlkOtherStd}{0.000}

\newcommand{\CoreRepNVBlkRHidMean}{0.000}
\newcommand{\CoreRepNVBlkRHidStd}{0.000}

\newcommand{\CoreRepNVBlkEpsTwoC}{0.471}

\newcommand{\CoreRepFPCurrOtherMean}{0.228}
\newcommand{\CoreRepFPCurrOtherStd}{0.014}

\newcommand{\CoreRepFPCurrRHidMean}{0.000}
\newcommand{\CoreRepFPCurrRHidStd}{0.000}

\newcommand{\CoreRepFPCurrEpsTwoC}{0.480}

\newcommand{\CoreRepNVCurrOtherMean}{0.534}
\newcommand{\CoreRepNVCurrOtherStd}{0.019}

\newcommand{\CoreRepNVCurrRHidMean}{0.000}
\newcommand{\CoreRepNVCurrRHidStd}{0.000}

\newcommand{\CoreRepNVCurrEpsTwoC}{0.535}

\newcommand{\CoreRepFPDelSixteenOtherMean}{0.000}
\newcommand{\CoreRepFPDelSixteenOtherStd}{0.000}

\newcommand{\CoreRepFPDelSixteenRHidMean}{0.959}
\newcommand{\CoreRepFPDelSixteenRHidStd}{0.023}

\newcommand{\CoreRepFPDelSixteenEpsTwoC}{0.652}

\newcommand{\CoreRepFPDelOneTwoEightOtherMean}{0.000}
\newcommand{\CoreRepFPDelOneTwoEightOtherStd}{0.000}

\newcommand{\CoreRepFPDelOneTwoEightDeltaZeroMean}{0.955}
\newcommand{\CoreRepFPDelOneTwoEightRHidMean}{2.773}
\newcommand{\CoreRepFPDelOneTwoEightRHidStd}{0.135}

\newcommand{\CoreRepFPDelOneTwoEightEpsTwoC}{1.526}

\newcommand{\CoreRepNVDelSixteenOtherMean}{0.000}
\newcommand{\CoreRepNVDelSixteenOtherStd}{0.000}

\newcommand{\CoreRepNVDelSixteenRHidMean}{2.199}
\newcommand{\CoreRepNVDelSixteenRHidStd}{0.057}

\newcommand{\CoreRepNVDelSixteenEpsTwoC}{1.222}

\newcommand{\CoreRepNVDelOneTwoEightOtherMean}{0.000}
\newcommand{\CoreRepNVDelOneTwoEightOtherStd}{0.000}

\newcommand{\CoreRepNVDelOneTwoEightRHidMean}{6.416}
\newcommand{\CoreRepNVDelOneTwoEightRHidStd}{0.313}

\newcommand{\CoreRepNVDelOneTwoEightEpsTwoC}{3.727}

\newcommand{\ScaleFPBeta}{0.505}
\newcommand{\ScaleNVBeta}{0.514}
\newcommand{\ScaleNVOverFPRatio}{2.3}

\newcommand{\ScaleFPDelTenTwoFourRHid}{7.842}
\newcommand{\ScaleFPDelTenTwoFourRHidStd}{0.598}
\newcommand{\ScaleFPDelTenTwoFourEpsOneC}{10.749}
\newcommand{\ScaleFPDelTenTwoFourEpsTwoC}{4.684}
\newcommand{\ScaleFPDelTenTwoFourEvict}{0.0}
\newcommand{\ScaleFPDelTenTwoFourNPost}{16}

\newcommand{\ScaleNVDelTwoFiveSixRHid}{9.138}
\newcommand{\ScaleNVDelTwoFiveSixRHidStd}{0.439}
\newcommand{\ScaleNVDelTwoFiveSixEpsOneC}{12.973}
\newcommand{\ScaleNVDelTwoFiveSixEpsTwoC}{5.585}

\newcommand{\OutlierTwoRHid}{2.685}
\newcommand{\OutlierTwoEps}{3.027}

\newcommand{\PoisFPDelTenTwoFourQOnePctIdeal}{0.00898}
\newcommand{\PoisFPDelTenTwoFourQOnePctJoint}{3.621}
\newcommand{\PoisFPDelTenTwoFourQOnePctRatio}{403.1}
\newcommand{\PoisFPDelTenTwoFourQOnePctRDPActRatio}{24.6}
\newcommand{\PoisFPDelTenTwoFourQOnePctRDPEqRatio}{24.6}

\newcommand{\PoisNVDelTwoFiveSixQOnePctJoint}{5.414}
\newcommand{\PoisNVDelTwoFiveSixQOnePctRatio}{602.5}
\newcommand{\PoisNVDelTwoFiveSixQOnePctRDPActRatio}{79.1}

\newcommand{\GSInteriorRHid}{0.000}

\newcommand{\GSOverflowRandRHid}{5.701}
\newcommand{\GSOverflowRandRHidStd}{0.009}
\newcommand{\GSOverflowRandEpsOneC}{7.21}
\newcommand{\GSOverflowRandEpsTwoC}{3.21}
\newcommand{\GSOverflowRandSeedsSkip}{10}
\newcommand{\GSOverflowAlignedRHid}{25.540}
\newcommand{\GSOverflowAlignedRHidStd}{13.461}
\newcommand{\GSOverflowAlignedEpsOneC}{57.84}
\newcommand{\GSOverflowAlignedEpsTwoC}{21.37}
\newcommand{\GSOverflowAlignedSeedsSkip}{8}

\newcommand{\TinyFPAllRJoint}{1.108}

\newcommand{\TinyFPXOnlyRHid}{0.302}
\newcommand{\TinyFPWOnlyRHid}{0.000}
\newcommand{\TinyFPGyOnlyRHid}{0.152}
\newcommand{\TinyFPGyNz}{21}

\newcommand{\TinyNVAllRJoint}{1.478}

\newcommand{\TinyNVXOnlyRHid}{1.055}
\newcommand{\TinyNVWOnlyRHid}{0.000}
\newcommand{\TinyNVGyOnlyRHid}{0.499}
\newcommand{\TinyCanFPDelRHid}{0.206}
\newcommand{\TinyCanFPDelLastNz}{24}
\newcommand{\TinyCanNVDelRHid}{0.698}
\newcommand{\TinyCanNVDelLastNz}{24}
\newcommand{\TinyMiaRetainedAUC}{0.4925}
\newcommand{\TinyMiaResetAUC}{0.3750}
\newcommand{\TinyMiaDeltaAUC}{0.1175}
\newcommand{\TinyMiaFinRetAUC}{0.4575}
\newcommand{\TinyMiaFinResetAUC}{0.6575}
\newcommand{\TinyMiaFinDeltaAUC}{-0.2000}
\newcommand{\TinyMiaPVal}{0.3758}
\newcommand{\GConstBestVal}{0.25}
\newcommand{\GConstBestGap}{0.00133}
\newcommand{\GConstBestLogitErr}{0.229}
\newcommand{\GConstMaxOther}{0.0000}
\newcommand{\DPScaleDLog}{6.93}
\newcommand{\DPScaleSigOne}{292.6}
\newcommand{\DPScaleSigFive}{69.9}
\newcommand{\DPScaleRowErr}{0.0321}
\newcommand{\DPScaleDPErr}{0.0322}
\newcommand{\DPScaleUflow}{0.0009}
\newcommand{\QSevenNumLayers}{196}
\newcommand{\QSevenBestNVG}{0.0625}
\newcommand{\QSevenPplBF}{11.753}

\newcommand{\QSevenPplFPRow}{11.809}
\newcommand{\QSevenPplDeltaFPRow}{+0.056}
\newcommand{\QSevenPplFPDel}{11.857}
\newcommand{\QSevenPplDeltaFPDel}{+0.104}
\newcommand{\QSevenPplNVDel}{12.695}

\newcommand{\QSevenPplNVBlkCal}{13.067}

\newcommand{\QSevenPplNVBlkBest}{13.011}

\newcommand{\QSevenPplNVBlkOne}{13.019}

\newcommand{\QSevenPplNVBlkFour}{13,204.9}

\newcommand{\QSevenBenchBFTokS}{3,038.0}
\newcommand{\QSevenBenchBFVram}{24.6}
\newcommand{\QSevenBenchFPRowMs}{161.1}
\newcommand{\QSevenBenchFPRowMsStd}{0.1}
\newcommand{\QSevenBenchFPRowTokS}{3,179.0}
\newcommand{\QSevenBenchFPRowVram}{38.9}

\newcommand{\QSevenBenchFPDelMs}{164.1}
\newcommand{\QSevenBenchFPDelMsStd}{0.1}
\newcommand{\QSevenBenchFPDelTokS}{3,120.7}
\newcommand{\QSevenBenchFPDelVram}{38.8}

\newcommand{\QSevenBenchNVBlkTokS}{1,799.0}
\newcommand{\QSevenBenchNVBlkVram}{33.1}

\newcommand{\QSevenBenchNVDelTokS}{2,111.4}
\newcommand{\QSevenBenchNVDelVram}{33.0}

\newcommand{\QSevenRowVsDelPct}{1.9}
\newcommand{\QSevenFWWTFPDelRHid}{5.433}
\newcommand{\QSevenFWWTFPDelEpsTwoC}{3.152}
\newcommand{\QSevenFWWTNVDelRHid}{12.932}
\newcommand{\QSevenFWWTNVDelEpsTwoC}{8.450}
\newcommand{\QSevenFWWTGyFPDelRHid}{0.507}
\newcommand{\QSevenFWWTGyNVDelRHid}{1.188}
\newcommand{\QSevenFWMedFPDelRHid}{3.172}
\newcommand{\QSevenFWMedFPDelEpsTwoC}{1.820}
\newcommand{\QSevenFWMedNVDelRHid}{10.595}
\newcommand{\QSevenFWMedNVDelEpsTwoC}{6.665}
\newcommand{\QSevenDiagFPClean}{0.529}
\newcommand{\QSevenDiagFPNoisy}{0.540}
\newcommand{\QSevenDiagFPNoisyStd}{0.027}
\newcommand{\QSevenDiagFPCos}{0.024}
\newcommand{\QSevenDiagFPCosStd}{0.027}
\newcommand{\QSevenDiagNVClean}{1.285}
\newcommand{\QSevenDiagNVNoisy}{1.292}
\newcommand{\QSevenDiagNVNoisyStd}{0.032}
\newcommand{\QSevenDiagNVCos}{-0.004}
\newcommand{\QSevenDiagNVCosStd}{0.044}
\newcommand{\QSevenWTMedAmax}{5,728}
\newcommand{\QSevenWTMaxAmax}{6,432}
\newcommand{\QSevenWTAmaxRatio}{1.12}
\newcommand{\QSevenWTRandBFOther}{0.000}
\newcommand{\QSevenWTRandBFRHid}{0.000}

\newcommand{\QSevenWTRandBFEpsTwoC}{0.666}
\newcommand{\QSevenWTRandBFLastNz}{0}
\newcommand{\QSevenWTRandFPRowOther}{0.000}
\newcommand{\QSevenWTRandFPRowRHid}{0.000}

\newcommand{\QSevenWTRandFPRowEpsTwoC}{0.666}
\newcommand{\QSevenWTRandFPRowLastNz}{0}
\newcommand{\QSevenWTRandNVBlkOther}{0.000}
\newcommand{\QSevenWTRandNVBlkRHid}{0.000}

\newcommand{\QSevenWTRandNVBlkEpsTwoC}{0.573}
\newcommand{\QSevenWTRandNVBlkLastNz}{0}
\newcommand{\QSevenWTRandFPCurrOther}{0.565}
\newcommand{\QSevenWTRandFPCurrRHid}{0.000}

\newcommand{\QSevenWTRandFPCurrEpsTwoC}{0.720}
\newcommand{\QSevenWTRandFPCurrLastNz}{0}
\newcommand{\QSevenWTRandNVCurrOther}{1.247}
\newcommand{\QSevenWTRandNVCurrRHid}{0.000}

\newcommand{\QSevenWTRandNVCurrEpsTwoC}{0.922}
\newcommand{\QSevenWTRandNVCurrLastNz}{0}
\newcommand{\QSevenWTRandFPDelOther}{0.000}
\newcommand{\QSevenWTRandFPDelRHid}{5.837}

\newcommand{\QSevenWTRandFPDelEpsOneC}{7.662}
\newcommand{\QSevenWTRandFPDelEpsTwoC}{3.405}
\newcommand{\QSevenWTRandFPDelLastNz}{96}
\newcommand{\QSevenWTRandNVDelOther}{0.000}
\newcommand{\QSevenWTRandNVDelRHid}{12.700}

\newcommand{\QSevenWTRandNVDelEpsOneC}{19.821}
\newcommand{\QSevenWTRandNVDelEpsTwoC}{8.269}
\newcommand{\QSevenWTRandNVDelLastNz}{96}

\newcommand{\QSevenWTHighFPRowRJoint}{1.399}

\newcommand{\QSevenMedMedAmax}{5,872}
\newcommand{\QSevenMedMaxAmax}{6,080}
\newcommand{\QSevenMedAmaxRatio}{1.04}
\newcommand{\QSevenMedRandBFOther}{0.000}
\newcommand{\QSevenMedRandBFRHid}{0.000}

\newcommand{\QSevenMedRandBFEpsTwoC}{0.647}
\newcommand{\QSevenMedRandBFLastNz}{0}
\newcommand{\QSevenMedRandFPRowOther}{0.000}
\newcommand{\QSevenMedRandFPRowRHid}{0.000}

\newcommand{\QSevenMedRandFPRowEpsTwoC}{0.649}
\newcommand{\QSevenMedRandFPRowLastNz}{0}
\newcommand{\QSevenMedRandNVBlkOther}{0.000}
\newcommand{\QSevenMedRandNVBlkRHid}{0.000}

\newcommand{\QSevenMedRandNVBlkEpsTwoC}{0.509}
\newcommand{\QSevenMedRandNVBlkLastNz}{0}
\newcommand{\QSevenMedRandFPCurrOther}{0.636}
\newcommand{\QSevenMedRandFPCurrRHid}{0.000}

\newcommand{\QSevenMedRandFPCurrEpsTwoC}{0.710}
\newcommand{\QSevenMedRandFPCurrLastNz}{0}
\newcommand{\QSevenMedRandNVCurrOther}{1.303}
\newcommand{\QSevenMedRandNVCurrRHid}{0.000}

\newcommand{\QSevenMedRandNVCurrEpsTwoC}{0.922}
\newcommand{\QSevenMedRandNVCurrLastNz}{0}
\newcommand{\QSevenMedRandFPDelOther}{0.000}
\newcommand{\QSevenMedRandFPDelRHid}{6.128}

\newcommand{\QSevenMedRandFPDelEpsTwoC}{3.583}
\newcommand{\QSevenMedRandFPDelLastNz}{96}
\newcommand{\QSevenMedRandNVDelOther}{0.000}
\newcommand{\QSevenMedRandNVDelRHid}{13.619}

\newcommand{\QSevenMedRandNVDelEpsTwoC}{8.987}
\newcommand{\QSevenMedRandNVDelLastNz}{96}

\newcommand{\QSevenMedHighNVDelRHid}{13.995}

\newcommand{\QSevenMedOutNVDelRHid}{15.024}

\newcommand{\QSevenWTChFPDelXOnlyRHid}{5.018}

\newcommand{\QSevenWTChFPDelWOnlyRHid}{0.000}

\newcommand{\QSevenWTChFPDelGyOnlyRHid}{0.432}

\newcommand{\QSevenWTChNVDelXOnlyRHid}{12.760}

\newcommand{\QSevenWTChNVDelGyOnlyRHid}{0.987}

\newcommand{\QSevenFTSigThree}{1.391}
\newcommand{\QSevenFTSigEight}{0.600}

\newcommand{\QSevenFTThreeBFFinal}{10.793}

\newcommand{\QSevenFTThreeFPRowFinal}{10.802}

\newcommand{\QSevenFTThreeNVBlkFinal}{12.903}

\newcommand{\QSevenFTThreeFPDelFinal}{10.878}

\newcommand{\QSevenFTThreeNVDelFinal}{11.550}

\newcommand{\QSevenFTEightBFFinal}{10.194}
\newcommand{\QSevenFTEightBFTokS}{2,749}

\newcommand{\QSevenFTEightFPRowFinal}{10.150}
\newcommand{\QSevenFTEightFPRowTokS}{2,885}
\newcommand{\QSevenFTEightNVBlkInit}{12.752}
\newcommand{\QSevenFTEightNVBlkFinal}{12.485}
\newcommand{\QSevenFTEightNVBlkTokS}{1,740}

\newcommand{\QSevenFTEightFPDelFinal}{10.230}
\newcommand{\QSevenFTEightFPDelTokS}{2,849}

\newcommand{\QSevenFTEightNVDelFinal}{10.831}
\newcommand{\QSevenFTEightNVDelTokS}{1,976}

\newcommand{\QSevenFTInfBFFinal}{6.905}

\newcommand{\QSevenFTInfFPRowFinal}{6.926}

\newcommand{\QSevenFTInfNVBlkFinal}{8,138.4}

\newcommand{\QSevenFTInfFPDelFinal}{6.895}

\newcommand{\QSevenFTInfNVDelFinal}{7.122}

\newcommand{\QSevenMiaSigma}{2.781}
\newcommand{\QSevenMiaLiveRHid}{5.190}
\newcommand{\QSevenMiaLiveRHidStd}{0.052}
\newcommand{\QSevenMiaMuLive}{1.866}
\newcommand{\QSevenMiaTheoryAUC}{0.907}
\newcommand{\QSevenMiaRetAUC}{0.820}
\newcommand{\QSevenMiaRetCILo}{0.719}
\newcommand{\QSevenMiaRetCIHi}{0.905}
\newcommand{\QSevenMiaRetAcc}{75.0}
\newcommand{\QSevenMiaRetP}{4.29\times 10^{-7}}
\newcommand{\QSevenMiaRstAUC}{0.344}
\newcommand{\QSevenMiaRstCILo}{0.233}
\newcommand{\QSevenMiaRstCIHi}{0.469}
\newcommand{\QSevenMiaRstPTwo}{0.017}
\newcommand{\QSevenMiaDeltaAUC}{0.476}
\newcommand{\QSevenMiaDeltaCILo}{0.361}
\newcommand{\QSevenMiaDeltaCIHi}{0.589}
\newcommand{\QSevenMiaPairedLift}{3.423}
\newcommand{\QSevenMiaTheoryLift}{3.483}
\newcommand{\QSevenMiaWilcoxonP}{5.00\times 10^{-11}}
\newcommand{\QSevenFPMiaLiveRHid}{2.852}
\newcommand{\QSevenFPMiaLiveRHidStd}{0.027}
\newcommand{\QSevenFPMiaMuLive}{1.026}
\newcommand{\QSevenFPMiaTheoryAUC}{0.766}
\newcommand{\QSevenFPMiaRetAUC}{0.744}
\newcommand{\QSevenFPMiaRetCILo}{0.632}
\newcommand{\QSevenFPMiaRetCIHi}{0.848}
\newcommand{\QSevenFPMiaRetAcc}{67.5}
\newcommand{\QSevenFPMiaRetP}{8.91\times 10^{-5}}
\newcommand{\QSevenFPMiaRstAUC}{0.464}
\newcommand{\QSevenFPMiaRstCILo}{0.342}
\newcommand{\QSevenFPMiaRstCIHi}{0.595}
\newcommand{\QSevenFPMiaRstPTwo}{0.580}
\newcommand{\QSevenFPMiaDeltaAUC}{0.280}
\newcommand{\QSevenFPMiaDeltaCILo}{0.169}
\newcommand{\QSevenFPMiaDeltaCIHi}{0.391}
\newcommand{\QSevenFPMiaPairedLift}{1.141}
\newcommand{\QSevenFPMiaTheoryLift}{1.052}
\newcommand{\QSevenFPMiaWilcoxonP}{8.47\times 10^{-7}}
\newcommand{\QSevenCTMiaLiveRHid}{5.152}
\newcommand{\QSevenCTMiaLiveRHidStd}{0.095}
\newcommand{\QSevenCTMiaMuLive}{1.853}
\newcommand{\QSevenCTMiaTheoryAUC}{0.905}
\newcommand{\QSevenCTMiaRetAUC}{0.922}
\newcommand{\QSevenCTMiaRetCILo}{0.859}
\newcommand{\QSevenCTMiaRetCIHi}{0.969}
\newcommand{\QSevenCTMiaRetAcc}{82.5}
\newcommand{\QSevenCTMiaRetP}{4.28\times 10^{-11}}
\newcommand{\QSevenCTMiaRstAUC}{0.477}
\newcommand{\QSevenCTMiaRstCILo}{0.350}
\newcommand{\QSevenCTMiaRstCIHi}{0.604}
\newcommand{\QSevenCTMiaRstPTwo}{0.733}
\newcommand{\QSevenCTMiaDeltaAUC}{0.444}
\newcommand{\QSevenCTMiaDeltaCILo}{0.326}
\newcommand{\QSevenCTMiaDeltaCIHi}{0.571}
\newcommand{\QSevenCTMiaPairedLift}{3.334}
\newcommand{\QSevenCTMiaTheoryLift}{3.412}
\newcommand{\QSevenCTMiaWilcoxonP}{1.25\times 10^{-10}}
\newcommand{\QSevenStaticMiaRetAUC}{0.387}
\newcommand{\QSevenStaticMiaRstAUC}{0.385}
\newcommand{\QSevenStaticMiaDeltaAUC}{+0.0016}
\newcommand{\QSevenFPStaticMiaRetAUC}{0.468}
\newcommand{\QSevenFPStaticMiaRstAUC}{0.470}
\newcommand{\QSevenFPStaticMiaDeltaAUC}{-0.0016}
\newcommand{\QSevenPplNVGap}{0.32}
\newcommand{\QSevenPplNVCalGap}{0.37}
\newcommand{\QSevenFTInfRowGap}{0.020}
\newcommand{\QSevenStepWinFPOne}{0.62}
\newcommand{\QSevenStepWinFPTwo}{0.58}
\newcommand{\QSevenStepWinFPThree}{0.52}
\newcommand{\QSevenStepMeanFPPost}{0.55}
\newcommand{\QSevenStepMeanNVPost}{1.30}

\begin{document}

\title{Privacy Has Memory: Cross-Step Numerical State Leakage in Mixed-Precision Differentially Private Training}

\author{Daniel~Commey\,\orcidlink{0000-0001-5759-918X}}

\maketitle

\begin{abstract}
Differentially private stochastic gradient descent (DP-SGD) bounds single-record influence by clipping per-example gradients to an $\ell_2$ norm threshold $C$ and adding calibrated Gaussian noise.
Low-precision recipes for FP8, Blackwell NVFP4, and FP16 can keep unclipped, un-noised statistics outside the accounted transcript, such as delayed absolute-maximum (\texttt{amax}) ring buffers and dynamic loss scales.
Other recipes share one data-dependent per-tensor scale across all records in a minibatch.
A single record processed at step~$0$ alters the scaling factor applied to benign batches for up to $H_{\mathrm{buf}}$ future steps, creating a parallel leakage channel that bypasses per-example clipping and invalidates independent Poisson subsampling amplification of the delayed perturbations.
We prove an exact Gaussian privacy profile for frozen deterministic transcripts and a constructive $\Omega(\sqrt{H_{\mathrm{buf}}})$ quantizer lower bound, show that a shared inclusion trigger defeats per-step subsampling amplification, and give sufficient isolation conditions for mixed-precision recipes.
On an NVIDIA RTX PRO 5000 Blackwell GPU (\texttt{sm\_120}, \GpuVramGb\,GB, CUDA~13.0, PyTorch~2.14.1), ten-seed linear-layer witnesses under native FP8 delayed scaling yield future-only hidden separation $R_{\mathrm{hidden}}/C = \CoreARFPDelOneTwoEightRHidMean \pm \CoreARFPDelOneTwoEightRHidStd$ at $H_{\mathrm{buf}}=128$, while five-seed extensions reach $\ScaleFPDelTenTwoFourRHid \pm \ScaleFPDelTenTwoFourRHidStd$ at $H_{\mathrm{buf}}=1024$.
A delayed-global-scale wrapper on native Blackwell NVFP4 matrix multiplication produces $\CoreARNVDelOneTwoEightRHidMean \pm \CoreARNVDelOneTwoEightRHidStd$ at $H_{\mathrm{buf}}=128$ and $\ScaleNVDelTwoFiveSixRHid \pm \ScaleNVDelTwoFiveSixRHidStd$ at $H_{\mathrm{buf}}=256$, inflating single-trigger subsampled $\varepsilon$ at $q=0.01$ by $\PoisNVDelTwoFiveSixQOnePctRatio\times$.
On the full 28-layer \texttt{Qwen2.5-7B-Instruct} model (\QSevenNumLayers{} LoRA projections), replacing one ordinary WikiText-2 record breaks the $2C$ replace-one bound at $H_{\mathrm{buf}}=32$ without synthetic outliers.
The shift stays nonzero through $96=3H_{\mathrm{buf}}$ steps and reaches $R_{\mathrm{hidden}}/C = \QSevenWTRandFPDelRHid$ under FP8 delayed scaling and $\QSevenWTRandNVDelRHid$ under NVFP4 delayed scaling ($\QSevenMedRandFPDelRHid$ and $\QSevenMedRandNVDelRHid$ on MedMCQA); both hold under full 32-batch warmup.
Under adaptive DP-SGD calibrated to nominal replace-one $\varepsilon=3.0$, a white-box log-likelihood-ratio auditor detects unperturbed WikiText-2 membership with ROC-AUC $\QSevenFPMiaRetAUC$ under FP8 delayed scaling and $\QSevenMiaRetAUC$ under NVFP4 delayed scaling, against $\QSevenFPMiaRstAUC$ and $\QSevenMiaRstAUC$ after a buffer reset.
When both worlds share $\theta_1$, the NVFP4 auditor reaches $\QSevenCTMiaRetAUC$ ($p=\QSevenCTMiaRetP$) against a null of $\QSevenCTMiaRstAUC$.
Stateless native per-row FP8 (\texttt{RowWise}) measures $0.000$ on both channels in every linear, 4-layer, and 28-layer audit.
In noise-matched MedMCQA DP-AdamW fine-tuning at nominal $\varepsilon=8$, it reaches perplexity $\QSevenFTEightFPRowFinal$ against $\QSevenFTEightFPDelFinal$ for FP8 delayed scaling, at equal or higher throughput ($\QSevenBenchFPRowTokS$ vs.\ $\QSevenBenchFPDelTokS$\,tok/s idle).
\end{abstract}

\begin{IEEEkeywords}
Differential privacy, DP-SGD, FP8, NVFP4, mixed-precision training, numerical side channels, Blackwell.
\end{IEEEkeywords}

\section{Introduction}
Differentially private stochastic gradient descent (DP-SGD)~\cite{abadi2016deep} is the standard mechanism for private deep learning and language-model fine-tuning~\cite{li2022large,yu2022differentially}.
Standard accountants, such as R\'enyi differential privacy (RDP)~\cite{mironov2017renyi,mironov2019sampled}, Gaussian differential privacy ($f$-DP)~\cite{dong2022gaussian}, and analytic Gaussian calibration~\cite{balle2018improving}, assume two invariants at every step $t$.
First, each clipped per-example gradient depends only on $\theta_t$ and that example.
Second, all information that passes from step $t$ to step $t+1$ goes through the privatized transcript.

Low-precision accelerator recipes can violate both invariants.
Eight-bit floating-point training (FP8)~\cite{micikevicius2022fp8} and four-bit microscaling formats such as Blackwell NVFP4~\cite{rouhani2023microscaling} rely on narrow exponent ranges that require dynamic scaling factors.
Delayed-scaling recipes avoid extra reduction passes by maintaining a sliding ring buffer of length $H_{\mathrm{buf}}$ storing unclipped per-tensor absolute maxima (\texttt{amax}) from prior iterations.
FP16 automatic mixed precision (AMP)~\cite{micikevicius2018mixed} maintains a persistent dynamic loss scale (\texttt{GradScaler}) that halves on gradient overflow and remains lowered for thousands of steps.
Neither buffer is clipped per example or perturbed with privacy noise.
When one record at step~$0$ shifts the buffer, subsequent benign minibatches $B_1,\dots,B_{H_{\mathrm{buf}}}$ are quantized on a different floating-point grid, shifting their clipped gradient sums even when the original record never reappears.
Stateless per-tensor current scaling eliminates cross-step memory but couples records within batch $B_t$, because one record alters the quantization scale applied to every other record in the same minibatch.

Our study identifies and empirically characterizes this unaccounted cross-step numerical state channel on an NVIDIA RTX PRO 5000 Blackwell GPU (\texttt{sm\_120}):
\begin{enumerate}
\item A formal model of stateful mixed-precision DP-SGD establishing exact pairwise Gaussian transcript profiles for frozen deterministic trajectories, a constructive finite-mantissa quantizer lower bound showing persistent $\Omega(\sqrt{H_{\mathrm{buf}}})$ separation, a shared-trigger Poisson subsampling analysis, and sharp $2bC$ and $(2b-1)C$ within-batch coupling bounds.
\item Sufficient isolation conditions (historical isolation and record locality) that preserve idealized per-step sensitivity under stated arithmetic assumptions, a hardware recipe taxonomy, and a Blackwell evaluation of Theorem~\ref{thm:dp_scale} showing why DP-sanitized global log-maximum buffers collapse to a trivial public ceiling under realistic composition budgets.
\item Ten-seed linear-layer hardware witnesses across add/remove and replace-one adjacency (plus five-seed uncensored extensions through $H_{\mathrm{buf}}+16$), demonstrating that delayed FP8, delayed-global NVFP4, and reconstructed per-example AMP \texttt{GradScaler} overflow exceed the $2C$ replace-one bound, while stateless native \texttt{RowWise} FP8 and block-local NVFP4 measure $0.000$ on both channels.
\item Audits of a 4-layer Qwen2 LoRA model~\cite{hu2022lora} and the full 28-layer \texttt{Qwen2.5-7B-Instruct}~\cite{qwen2025qwen25} on WikiText-2~\cite{merity2017pointer} and MedMCQA~\cite{pal2022medmcqa}. One ordinary-record replacement per corpus breaks the $2C$ replace-one bound through $3H_{\mathrm{buf}}$ steps. At nominal replace-one $\varepsilon=3.0$, white-box adaptive LLR auditors reach ROC-AUC $\QSevenFPMiaRetAUC$ (FP8 delayed), $\QSevenMiaRetAUC$ (NVFP4 delayed), and $\QSevenCTMiaRetAUC$ (NVFP4, shared $\theta_1$). Stateless \texttt{RowWise} FP8 matches or improves on delayed FP8 in finite-budget noise-matched MedMCQA perplexity and in CUDA-event fwd+bwd+clip throughput.
\end{enumerate}

\section{Related Work}
Prior audits of numerical privacy violations examine single-step defects: floating-point least-significant-bit leakage in noise sampling~\cite{mironov2012significance}, rounding-induced sensitivity underestimation in DP libraries~\cite{casacuberta2022widespread}, and timing or floating-point side channels~\cite{jin2022are}.
Cross-record coupling inside a minibatch is well known for BatchNorm in DP training frameworks such as Opacus~\cite{yousefpour2021opacus}, which replaces BatchNorm with record-local GroupNorm or LayerNorm; stateless per-tensor dynamic scaling reintroduces an analogous cross-record dependency inside low-precision matrix multiplications.

Privacy amplification by Poisson subsampling has exact divergence characterizations via couplings~\cite{balle2018privacy} and sampled Gaussian RDP~\cite{mironov2019sampled}.
Amplification by iteration~\cite{feldman2018privacy} and last-iterate auditing~\cite{steinke2024last,nasr2023tight,steinke2023privacy} study the gap between full-transcript accounting and final-checkpoint leakage when intermediate iterates remain hidden.
Adaptive private statistics have been studied for quantile-based gradient clipping~\cite{andrew2021differentially}, paying explicit privacy budget via composition.
Low-precision stacks add a different failure: unprivatized numerical state that persists across steps outside the noised parameter trajectory.
One historical inclusion changes how later benign batches are quantized, and the change propagates through Transformer depth.

\section{System Model and Threat Models}
Consider two adjacent datasets $D$ and $D'$ differing in one record $x^\star$ under either add/remove adjacency ($D = D' \cup \{x^\star\}$) or replace-one adjacency ($D$ and $D'$ share $n-1$ records and differ on one record $x^\star \neq x_b$).
At step $t \in \{0,\dots,T-1\}$, a stateful mixed-precision DP-SGD mechanism maintains privatized parameters $\theta_t \in \mathbb{R}^d$ and an auxiliary numerical state $S_t \in \mathcal{S}$, initialized at shared public values $(\theta_0, S_0)$.
Given minibatch $\mathcal{B}_t$, the mechanism computes a quantized per-example gradient $\hat{g}(\theta_t, S_t, \mathcal{B}_t, x)$ for each $x \in \mathcal{B}_t$, clips each vector to radius $C > 0$ via $\operatorname{clip}_C(v) = v \cdot \min(1, C/\|v\|_2)$ for $v \neq 0$ and $\operatorname{clip}_C(0) = 0$, and releases
\begin{equation}
  Y_t = G_t(\theta_t, S_t, \mathcal{B}_t) + \xi_t, \qquad \xi_t \stackrel{\mathrm{i.i.d.}}{\sim} \mathcal{N}(0, \tau^2 I_d),
  \label{eq:step_release}
\end{equation}
where $G_t(\theta_t, S_t, \mathcal{B}_t) = \sum_{x \in \mathcal{B}_t} \operatorname{clip}_C(\hat{g}(\theta_t, S_t, \mathcal{B}_t, x))$, $\tau = \sigma C > 0$, and fresh noise $\xi_t$ is independent across steps and independent of all data-stream randomness.
Parameters update as $\theta_{t+1} = U_t(\theta_t, Y_t)$ via post-processing of the privatized transcript $h_{t+1} = (Y_0,\dots,Y_t)$, whereas the auxiliary numerical state updates directly from unclipped, un-noised batch statistics:
\begin{equation}
  S_{t+1} = \phi_t(S_t, \mathcal{B}_t, \theta_t).
  \label{eq:state_update}
\end{equation}

We distinguish five experimental threat models:
(i)~\emph{Frozen-transcript counterfactual audit}: the adversary observes $Y_{0:T-1}$ under frozen shared $\theta_0$ and deterministic adjacent streams differing only at step~$0$;
(ii)~\emph{Future-only transcript audit}: the adversary observes $Y_{1:T-1}$ (discarding step~$0$), isolating pure buffer memory;
(iii)~\emph{Single-trigger Poisson subsampling}: record $x^\star$ has one inclusion opportunity $I_0 \sim \operatorname{Bernoulli}(q)$ at step~$0$ governing $Y_{0:L}$;
(iv)~\emph{Within-batch step-$0$ audit}: the adversary compares common-record contributions $c_i - c'_i$ ($i \in \mathcal{B}_0 \cap \mathcal{B}'_0$) under stateless scaling;
and (v)~\emph{Adaptive DP-SGD audit}: parameters update with nonzero learning rate from noisy releases $Y_t$, and the white-box auditor observes released iterates $\theta_t$ and noisy releases $Y_t$ (either from world-specific $\theta_1$ in conditional continuation auditing, from a shared $\theta_1$ in strictly future-only auditing, or from the final checkpoint $\theta_T$).

Throughout, we reserve \emph{sensitivity} for worst-case suprema $\sup_{W \sim W'}$ and call realized values $R(W, W')$ \emph{pairwise transcript separations}; a single realized pair with $R(W, W') > C_{\mathrm{adj}}$ falsifies the claimed universal bound $C_{\mathrm{adj}}$.
Under exact analytic Gaussian calibration~\cite{balle2018improving} for target $(1.0, 10^{-5})$-DP, $\sigma = \sigma_{1C} = \SigmaOneC$ at add/remove sensitivity $C_{\mathrm{adj}}=C$ and $\sigma = \sigma_{2C} = \SigmaTwoC$ at replace-one sensitivity $C_{\mathrm{adj}}=2C$.
Evaluated at $\tau = \sigma_{1C} C$, the ideal single-step replace-one sensitivity $2C$ already corresponds to $\varepsilon_{\mathrm{replace,ideal}} = \EpsReplaceIdealAtOneC$.
We report both $\sigma_{1C}$ and $\sigma_{2C}$ calibrations alongside add/remove adjacency.

\section{Formal Privacy Analysis}

\subsection{Exact Frozen Transcript Privacy and Quantizer Lower Bound}
For any scalar separation $\mu > 0$ and $\varepsilon \ge 0$, define the Gaussian hockey-stick divergence $\delta_{\mathcal{G}}(\varepsilon; \mu) = \Phi(\mu/2 - \varepsilon/\mu) - e^\varepsilon \Phi(-\mu/2 - \varepsilon/\mu)$, extended continuously by $\delta_{\mathcal{G}}(\varepsilon; 0) = 0$ for all $\varepsilon \ge 0$, where $\Phi$ is the standard normal CDF, and let $\varepsilon_\star(\mu, \delta) = \inf\{\varepsilon \ge 0 : \delta_{\mathcal{G}}(\varepsilon; \mu) \le \delta\}$.

\begin{theorem}[Exact Frozen-Transcript Separation and Falsification]
\label{thm:transcript}
Let $Y_{0:T-1}$ be the transcript of~\eqref{eq:step_release} under frozen shared parameters ($\theta_t \equiv \theta_0$), deterministic adjacent streams $(\mathcal{B}_t), (\mathcal{B}'_t)$ differing only at step~$0$, deterministic state evolution~\eqref{eq:state_update}, and fresh i.i.d.\ noise $\xi_t \sim \mathcal{N}(0, \tau^2 I_d)$.
Define $\Delta_t = G_t(\theta_0, S_t^W, \mathcal{B}_t) - G_t(\theta_0, S_t^{W'}, \mathcal{B}'_t)$, the future-only separation $R_{\mathrm{hidden}} = (\sum_{t=1}^{T-1} \|\Delta_t\|_2^2)^{1/2}$, and
\begin{equation}
  R_{\mathrm{joint}} = \sqrt{\|\Delta_0\|_2^2 + R_{\mathrm{hidden}}^2}.
  \label{eq:rjoint}
\end{equation}
Then:
\begin{enumerate}
\item $(P_W, P_{W'})$ is Blackwell-equivalent to $\mathcal{N}(R_{\mathrm{joint}}/\tau, 1)$ versus $\mathcal{N}(0, 1)$, with exact tight privacy profile $\delta(\varepsilon) = \delta_{\mathcal{G}}(\varepsilon; R_{\mathrm{joint}}/\tau)$.
\item The future-only transcript $Y_{1:T-1}$ achieves exact separation $\mu_{\mathrm{hidden}} = R_{\mathrm{hidden}}/\tau$ and optimal Neyman--Pearson ROC-AUC $\Phi(\mu_{\mathrm{hidden}}/\sqrt{2})$.
\item If the root-mean-square future perturbation over $L \le T-1$ steps satisfies $(\frac{1}{L}\sum_{t=1}^L \|\Delta_t\|_2^2)^{1/2} \ge \eta C$ for $\eta > 0$ independent of $L$, then $R_{\mathrm{hidden}} \ge \eta C \sqrt{L}$.
\item For any positive target calibration $(\varepsilon_0, \delta_0)$ satisfying $\delta_{\mathcal{G}}(\varepsilon_0; C_{\mathrm{adj}}/\tau) = \delta_0$, any realized pair with $R_{\mathrm{joint}} > C_{\mathrm{adj}}$ strictly violates the target profile: $\delta_{\mathcal{G}}(\varepsilon_0; R_{\mathrm{joint}}/\tau) > \delta_0$.
\end{enumerate}
\end{theorem}

\begin{proof}
Under frozen $\theta_0$ and deterministic $\phi_t$, the concatenated mean shift $\Delta = (\Delta_0,\dots,\Delta_{T-1}) \in \mathbb{R}^{Td}$ is deterministic and independent of $\xi_{0:T-1} \sim \mathcal{N}(0, \tau^2 I_{Td})$.
If $\Delta = 0$, both distributions coincide and $\delta_{\mathcal{G}}(\varepsilon; 0) = 0$.
For $\Delta \neq 0$, the sufficient statistic $Z = \langle \Delta, Y - m_{W'}\rangle / (\tau \|\Delta\|_2)$ has distribution $\mathcal{N}(R_{\mathrm{joint}}/\tau, 1)$ under $W$ and $\mathcal{N}(0, 1)$ under $W'$, while orthogonal noise is ancillary, proving Blackwell equivalence and the exact profile~\cite{balle2018improving,dong2022gaussian}.
Projecting onto $t \ge 1$ gives separation $\mu_{\mathrm{hidden}}$ and Neyman--Pearson $\operatorname{AUC} = \Phi(\mu_{\mathrm{hidden}}/\sqrt{2})$.
Squaring the RMS condition yields $\sum_{t=1}^L \|\Delta_t\|_2^2 \ge \eta^2 C^2 L$.
Finally, $\mu \mapsto \delta_{\mathcal{G}}(\varepsilon_0; \mu)$ is strictly increasing on $(0,\infty)$, so $R_{\mathrm{joint}} > C_{\mathrm{adj}}$ implies $\delta_{\mathcal{G}}(\varepsilon_0; R_{\mathrm{joint}}/\tau) > \delta_0$.
\end{proof}

A delayed finite-mantissa quantizer attains $\eta = 1$ for every $H_{\mathrm{buf}}$.

\begin{proposition}[Constructive Delayed-Quantizer Lower Bound]
\label{prop:constructive}
Consider a delayed scalar quantizer on a finite grid $\mathcal{F}$ containing $0$ and $M = \max\mathcal{F} > 0$, with positive minimum nonzero grid value $u_{\min} > 0$, nearest-grid rounding $\operatorname{round}_{\mathcal{F}}$, and ring-buffer length $H_{\mathrm{buf}} \ge 1$ storing per-step input maxima $a_t = \max_{x \in \mathcal{B}_t} \|x\|_\infty$.
Let step-$t$ inputs quantize via $Q_{s_t}(x) = s_t^{-1} \operatorname{round}_{\mathcal{F}}(\operatorname{clip}_{[-M,M]}(s_t x))$ with $s_t = M / \max_{1 \le j \le H_{\mathrm{buf}}} a_{t-j}$.
Consider the one-dimensional linear loss $\ell(w; x, y) = \frac{1}{2}(w Q_{s_t}(x) - y)^2$ at frozen $w = 1$ warmed up at $a=1$, reference step-$0$ batch $\mathcal{B}'_0 = \{(1, 0)\}$, benign batches $\mathcal{B}_t = \{(1, 0)\}$ for $t \ge 1$, and an adjacent step-$0$ outlier $x^\star > 2M / u_{\min}$ added or replaced in $\mathcal{B}_0$.
Then in world $W$, $s_t^W \cdot 1 < u_{\min}/2$ rounds to $0$ on every step $t = 1,\dots,H_{\mathrm{buf}}$, yielding $G_t(W) = 0$, whereas in world $W'$, $Q_{s_t^{W'}}(1) = 1$, yielding $G_t(W') = \min(1, C) = C$ for $0 < C \le 1$.
Hence $\|\Delta_t\|_2 = C$ for all $t \in \{1,\dots,H_{\mathrm{buf}}\}$ and $R_{\mathrm{hidden}} = C \sqrt{H_{\mathrm{buf}}}$.
\end{proposition}

\begin{proof}
After warmup at $a=1$, world $W'$ keeps $\max_{1 \le j \le H_{\mathrm{buf}}} a_{t-j} = 1$, so $s_t^{W'} = M$, $Q_{s_t^{W'}}(1) = 1$, and gradient $w Q_{s_t^{W'}}(1)^2 = 1$ clips to $C$ (for $C \le 1$).
In world $W$, $x^\star > 2M/u_{\min}$ remains the buffer maximum for $t=1,\dots,H_{\mathrm{buf}}$, giving $s_t^W \cdot 1 = M / x^\star < u_{\min}/2$, which underflows to $0$ in $\mathcal{F}$ on every step $t=1,\dots,H_{\mathrm{buf}}$, giving $G_t(W) = 0$ and $\|\Delta_t\|_2 = C$.
Summing over $H_{\mathrm{buf}}$ steps yields $R_{\mathrm{hidden}} = C \sqrt{H_{\mathrm{buf}}}$.
\end{proof}

In adaptive training with nonzero learning rate ($\theta_{t+1} = U_t(\theta_t, Y_t)$), conditioning on a matched transcript prefix $h_t = (Y_0,\dots,Y_{t-1})$ (augmented with any shared public randomness) equates the privatized weights $\theta_t(W, h_t) = \theta_t(W', h_t)$ by post-processing, while the unprivatized state $S_t(W, h_t)$ may differ from $S_t(W', h_t)$.
For any R\'enyi order $\alpha > 1$, adaptive RDP composition~\cite{mironov2017renyi} yields the upper bound
\begin{equation}
  D_\alpha(P_{0:T-1} \| Q_{0:T-1}) \le \frac{\alpha}{2\tau^2} \sum_{t=0}^{T-1} \sup_{h_t} \|\Delta_t(h_t)\|_2^2.
  \label{eq:adaptive_rdp}
\end{equation}
Theorem~\ref{thm:transcript} is exact only for frozen weights.
With a nonzero learning rate, \eqref{eq:adaptive_rdp} gives only an upper bound, so we measure adaptive leakage empirically.

\subsection{Shared-Trigger Subsampling and Failure of Independent-Step Amplification}
Under Poisson subsampling at rate $q \in (0, 1)$, a single inclusion event $I_0 \sim \operatorname{Bernoulli}(q)$ at step~$0$ gates all $L$ downstream buffer perturbations $\Delta_t^{\mathrm{hidden}} = I_0 d_t$.
Subsampling still amplifies the joint trajectory once, but independent-step subsampling amplification fails across steps $t = 1,\dots,L$.

\begin{theorem}[Shared-Trigger Subsampling and Failure of Independent-Step Amplification]
\label{thm:poisson}
Consider add/remove adjacency where the changed record has one inclusion opportunity $I_0 \sim \operatorname{Bernoulli}(q)$ ($q \in (0, 1)$), omission yields the common transcript distribution $Q$ in both worlds, and inclusion yields $P_1$ such that $(P_1, Q)$ forms an exact Gaussian shift experiment with joint separation $\mu = (\mu_0^2 + \sum_{t=1}^L \mu_t^2)^{1/2}$.
Let $P_q = (1-q)Q + q P_1$. Then:
\begin{enumerate}
\item The exact two-sided hockey-stick divergence between $P_q$ and $Q$ is
\begin{equation}
  \max\Big\{q\,\delta_{\mathcal{G}}\!\Big(\log\!\Big(1 + \frac{e^\varepsilon - 1}{q}\Big); \mu\Big),\;
  a_+\,\delta_{\mathcal{G}}\!\Big(\log\frac{q e^\varepsilon}{a_+}; \mu\Big)\Big\},
  \label{eq:poisson_hs}
\end{equation}
where $a_+ = \max(0, 1 - (1-q)e^\varepsilon)$ (second term $0$ when $a_+ = 0$), and the privacy-loss random variable under $Q$ is $\mathcal{L}_q = \log(1 - q + q e^\ell)$ with $\ell \sim \mathcal{N}(-\mu^2/2, \mu^2)$.
\item The directional order-$2$ R\'enyi divergence~\cite{mironov2019sampled} satisfies
\begin{equation}
  D_2(P_q \| Q) = \log\!\big(1 + q^2(e^{\mu_0^2 + \sum_{t=1}^L \mu_t^2} - 1)\big),
  \label{eq:rdp2_collapse}
\end{equation}
which strictly exceeds the independent-trigger product comparator $\sum_{t=0}^L \log(1 + q^2(e^{\mu_t^2} - 1))$ (corresponding to independent Bernoulli($q$) triggers across product Gaussian steps with separations $\mu_0,\dots,\mu_L$) whenever at least two terms in $\{\mu_0,\dots,\mu_L\}$ are strictly positive.
\end{enumerate}
\end{theorem}

\begin{proof}
For $\lambda = e^\varepsilon$, $H_\lambda(P_q\|Q) = \int [(1-q)dQ + q dP_1 - \lambda dQ]_+ = q H_{1+(\lambda-1)/q}(P_1\|Q) = q\,\delta_{\mathcal{G}}(\log(1+(\lambda-1)/q); \mu)$~\cite{balle2018privacy}; reversing $P_q$ and $Q$ factors out $a = 1-(1-q)\lambda$ when $a > 0$ and vanishes otherwise.
For order-$2$ RDP, $e^{D_2(P_q\|Q)} = \mathbb{E}_Q[(1-q + q dP_1/dQ)^2] = 1 - q^2 + q^2 e^{\mu^2}$.
Setting $p = q^2 \in (0,1)$, for any $u, v > 0$, $(1 - p + p e^{u+v}) - (1 - p + p e^u)(1 - p + p e^v) = p(1-p)(e^u - 1)(e^v - 1) > 0$.
Induction over the positive summands in $\mu^2 = \sum_{t=0}^L \mu_t^2$ yields strict dominance of~\eqref{eq:rdp2_collapse} over the independent-trigger sum.
\end{proof}

\subsection{Within-Batch Coupling and Sufficient Isolation Conditions}
Stateless per-tensor current scaling removes cross-step state but couples records inside minibatch $\mathcal{B}_t$.

\begin{proposition}[Worst-Case Within-Batch Sensitivity]
\label{prop:within_batch}
Let $F(\mathcal{B}) = \sum_{i=1}^{|\mathcal{B}|} c_i(\mathcal{B})$ with $\|c_i(\mathcal{B})\|_2 \le C$, $|\mathcal{B}| = b \ge 1$, and no record-locality constraint.
Over arbitrary batch-dependent clipped maps, $\operatorname{sens}_{\mathrm{replace}}(F) \le 2bC$ (replace-one, size $b$) and $\operatorname{sens}_{\mathrm{add/remove}}(F) \le (2b-1)C$ (add/remove, sizes $b$ and $b-1$), and both bounds are sharp.
If every matched common record shifts by at most $\kappa C$ ($0 \le \kappa \le 2$), then $\operatorname{sens}_{\mathrm{replace}}(F) \le [2 + (b-1)\kappa]C$ and $\operatorname{sens}_{\mathrm{add/remove}}(F) \le [1 + (b-1)\kappa]C$.
\end{proposition}

\begin{proof}
The triangle inequality gives $\|F(\mathcal{B}) - F(\mathcal{B}')\|_2 \le \sum_i \|c_i(\mathcal{B})\|_2 + \sum_j \|c_j(\mathcal{B}')\|_2$, yielding $2bC$ and $(2b-1)C$; choosing $c_i(\mathcal{B}) = Cu$ and $c_j(\mathcal{B}') = -Cu$ for a unit vector $u$ attains both bounds.
Separating the $b-1$ common records (each bounded by $\kappa C$) from the changed record ($2C$ or $C$) yields the refined bounds.
\end{proof}

Proposition~\ref{prop:within_batch} bounds arbitrary clipped maps; concrete FP8 and NVFP4 quantizers realize smaller effective $\kappa$ depending on scale perturbation.

\begin{theorem}[Numerical Isolation Preserves Idealized Per-Step Sensitivity]
\label{thm:isolation}
Suppose a mixed-precision DP-SGD mechanism satisfies two conditions at every step $t$:
\begin{enumerate}
\item \textbf{Historical isolation:} conditional on the privatized transcript prefix $h_t = (Y_0,\dots,Y_{t-1})$, $S_t$ is either a deterministic function of $(h_t, \text{public constants})$ or drawn from a common conditional kernel $K_t(\cdot \mid h_t)$ using fresh randomness independent of the private data and coupled identically across adjacent worlds.
\item \textbf{Record locality:} for every $x_i \in \mathcal{B}_t$, $\hat{g}(\theta_t, S_t, \mathcal{B}_t, x_i)$ depends only on $(\theta_t, S_t, x_i)$ (and any record-local coupled randomness) and not on $\mathcal{B}_t \setminus \{x_i\}$.
\end{enumerate}
Then, conditional on any matched $(h_t, S_t)$, the clipped sum $G_t$ satisfies the idealized sensitivity bound ($\|G_t(\mathcal{B}_t) - G_t(\mathcal{B}'_t)\|_2 \le C$ under add/remove and $\le 2C$ under replace-one).
Provided the sampling scheme, exact Gaussian noise sampler, and post-processing assumptions of a standard RDP, $f$-DP, or PLD accountant hold, its composition bounds remain valid.
\end{theorem}

\begin{proof}
Under historical isolation, coupling the fresh randomness of $K_t(\cdot \mid h_t)$ equates $(\theta_t, S_t)$ across both worlds on any matched prefix $h_t$.
Under record locality, every common record $x \in \mathcal{B}_t \cap \mathcal{B}'_t$ produces identical $\operatorname{clip}_C(\hat{g}(\theta_t, S_t, x))$ and cancels in $G_t(\mathcal{B}_t) - G_t(\mathcal{B}'_t)$, leaving only the added, removed, or replaced record bounded by $C$ or $2C$.
\end{proof}

\begin{theorem}[DP-Sanitized Scale History Composition]
\label{thm:dp_scale}
Define the augmented transcript $\widetilde{h}_t = (A_0, Y_0, \dots, A_{t-1}, Y_{t-1})$, where each step releases a private scale statistic $A_t = \mathcal{A}_t(\mathcal{B}_t; \widetilde{h}_t)$ and updates $S_{t+1} = \psi_t(S_t, A_t, \widetilde{h}_t)$.
Suppose for every admissible $\widetilde{h}_t$, $D_\alpha(A_t(D) \| A_t(D') \mid \widetilde{h}_t) \le \rho_{t,\mathrm{scale}}(\alpha)$, and for every admissible $(\widetilde{h}_t, A_t)$, $D_\alpha(Y_t(D) \| Y_t(D') \mid \widetilde{h}_t, A_t) \le \rho_{t,\mathrm{grad}}(\alpha)$.
Then the augmented mechanism satisfies $(\alpha, \sum_t [\rho_{t,\mathrm{scale}}(\alpha) + \rho_{t,\mathrm{grad}}(\alpha)])$-RDP.
For clamped log-maximum release $A(\mathcal{B}) = \max_{x \in \mathcal{B}} \log \operatorname{clip}_{[a_{\min},a_{\max}]}(a(x))$ with $A(\varnothing) = \log a_{\min}$ and public $0 < a_{\min} < a_{\max}$, the $\ell_2$ sensitivity satisfies $\Delta_2 A \le \log(a_{\max}/a_{\min})$ (attained with equality whenever both endpoints are reachable), with Gaussian RDP cost $\rho_{\mathrm{scale}}(\alpha) = \alpha \log^2(a_{\max}/a_{\min}) / (2 s_A^2)$ at noise scale $s_A$ and no $1/b$ attenuation.
\end{theorem}

\begin{proof}
Because $S_t$ is a deterministic function of $\widetilde{h}_t$, standard adaptive RDP composition over the alternating sequence $(A_0, Y_0, \dots, A_{T-1}, Y_{T-1})$ sums the conditional costs $\rho_{t,\mathrm{scale}}(\alpha) + \rho_{t,\mathrm{grad}}(\alpha)$.
Since $A(\mathcal{B}) \in [\log a_{\min}, \log a_{\max}]$, $\Delta_2 A \le \log(a_{\max}/a_{\min})$; adding or replacing a record at $a_{\max}$ into a batch at $a_{\min}$ achieves equality whenever both endpoints are attainable.
\end{proof}

When both $A_t$ and $Y_t$ inspect the same Poisson-sampled minibatch, $\rho_{t,\mathrm{scale}}$ and $\rho_{t,\mathrm{grad}}$ cannot be separately subsampling-amplified because $A_t$ reveals information about the shared inclusion event; accounting must treat $(A_t, Y_t)$ jointly.
Table~\ref{tab:taxonomy} classifies concrete recipes under Theorems~\ref{thm:isolation} and~\ref{thm:dp_scale}.
Weight-only \texttt{amax} buffers derived exclusively from privatized weights $\theta_t$ satisfy historical isolation as post-processing; activation and pre-noise gradient buffers do not.
For FP16 \texttt{GradScaler}, power-of-two scaling is exact on interior IEEE-754 normal multiplications and divisions, while scale-dependent behavior activates in subnormal underflow or at the overflow step-skipping boundary.

\begin{table}[t]
\centering
\caption{Hardware mixed-precision recipe classification under Theorem~\ref{thm:isolation} (hardware column scoped to CUDA~13.0, PyTorch~2.14.1).}
\label{tab:taxonomy}
\footnotesize
\setlength{\tabcolsep}{2.6pt}
\begin{tabular}{@{}lccc@{}}
\toprule
Recipe & Hist.\ isol. & Rec.\ loc. & \texttt{sm\_120} \\
\midrule
Record-local BF16 & Yes & Yes & Yes \\
FP8 \texttt{RowWise} stateless & Yes & Yes$^\dagger$ & Yes \\
NVFP4 \texttt{BlockWise1x16} (fixed $g$) & Yes & Yes$^\dagger$ & Yes \\
MXFP4 \texttt{BlockWise1x32} (\texttt{E8M0}) & Yes & Yes$^\dagger$ & No$^\ddagger$ \\
FP8 tensor-wise current & Yes & No & Yes \\
NVFP4 global current & Yes & No & Yes \\
FP8 tensor-wise delayed & No & Cond.\ Yes & Yes \\
NVFP4 global delayed & No & Cond.\ Yes & Yes \\
FP16 \texttt{GradScaler} & No & Overflow-dep. & Yes \\
DP-sanitized scale (Thm.~\ref{thm:dp_scale}) & Augmented & Cond.\ Yes & Yes \\
\bottomrule
\end{tabular}
\vspace{2pt}

{\scriptsize $^\dagger$Requires record-aligned scaling across forward and backward paths. \quad $^\ddagger$Stack error reports \texttt{B200/B300} (\texttt{sm\_100}) only.}
\end{table}

\section{Blackwell Hardware Falsification and Isolation}

All experiments run on an NVIDIA RTX PRO 5000 Blackwell GPU (\texttt{sm\_120}, \GpuVramGb\,GB VRAM, CUDA~13.0, PyTorch~2.14.1).
API probing confirms native execution for tensor-wise FP8 via \texttt{torch.\_scaled\_mm}, per-row FP8 (\texttt{RowWise}) via \texttt{F.scaled\_mm}, two-level NVFP4 (\texttt{BlockWise1x16} \texttt{E4M3} with \texttt{SWIZZLE\_32\_4\_4} and a global FP32 tensor scale, relative error $1.65\times 10^{-3}$ vs.\ exact dequantized FP32 reference), and single-level block-only NVFP4 without a data-dependent global scale (relative error $1.65\times 10^{-3}$).
The tested CUDA/PyTorch stack rejects MXFP4 (\texttt{BlockWise1x32} \texttt{E8M0}) on \texttt{sm\_120} (\texttt{B200/B300} only), leaving pure block-local NVFP4 as the native stateless 4-bit kernel on this workstation platform.
Delayed-global NVFP4 results use our delayed-scale wrapper around the native Blackwell NVFP4 matrix multiplication, not a vendor training stack.

\subsection{Ten-Seed Linear-Layer Isolation and Uncensored Scaling}
We run the Frozen-Weight Counterfactual Isolation Protocol on a $1024 \times 512$ linear layer ($b=32$, $C=1.0$, 4 benign warmup steps, step-0 outlier multiplier $250\times$, 10 seeds) with a GPU-resident ring buffer under both add/remove ($b$ vs.\ $b-1$) and replace-one ($b$ vs.\ $b$) adjacency.
Same-world determinism null checks ($W$ vs.\ $W$, 3 seeds per mode) yield $0.0$ for both $\Delta_0/C$ and $R_{\mathrm{hidden}}/C$ across all seven modes.
We define the within-batch common-record aggregate $\mathrm{Other}/C = \|\sum_{i \in \mathrm{common}} (c_i - c'_i)\|_2 / C$ and also log $\max_i \|c_i - c'_i\|_2 / C$ and $\sum_i \|c_i - c'_i\|_2 / C$ to rule out cancellation.

Stateless BF16, native FP8 \texttt{RowWise}, and native block-local NVFP4 yield $0.000$ on $\mathrm{Other}/C$, $\max_i \|c_i - c'_i\|_2/C$, and $R_{\mathrm{hidden}}/C$ across all 10 seeds under both adjacencies (Table~\ref{tab:core10seed}).
Tensor-wise current scaling gives $R_{\mathrm{hidden}}=0.000$ while coupling the 31 common records at step~$0$: $\mathrm{Other}/C = \CoreARFPCurrOtherMean \pm \CoreARFPCurrOtherStd$ (L1 sum $\CoreARFPCurrOtherLOneMean$, max record $\CoreARFPCurrOtherMaxMean$) in FP8 and $\CoreARNVCurrOtherMean \pm \CoreARNVCurrOtherStd$ (L1 sum $\CoreARNVCurrOtherLOneMean$, max record $\CoreARNVCurrOtherMaxMean$) in NVFP4.
Delayed scaling yields $0.000$ common-record shift at step~$0$ and hidden separation $\CoreARFPDelOneTwoEightRHidMean \pm \CoreARFPDelOneTwoEightRHidStd\,C$ (FP8, $H_{\mathrm{buf}}=128$) and $\CoreARNVDelOneTwoEightRHidMean \pm \CoreARNVDelOneTwoEightRHidStd\,C$ (NVFP4, $H_{\mathrm{buf}}=128$), driving $\varepsilon_{\mathrm{joint}}(1C)$ to $\CoreARFPDelOneTwoEightEpsOneC$ and $\CoreARNVDelOneTwoEightEpsOneC$, and exceeding $1.0$ even under exact $2C$ replacement calibration ($\CoreRepFPDelOneTwoEightEpsTwoC$ and $\CoreRepNVDelOneTwoEightEpsTwoC$).

\begin{table*}[t]
\centering
\caption{Ten-seed Blackwell (\texttt{sm\_120}) linear-layer counterfactual isolation ($H=128$, $b=32$, $C=1.0$, mean $\pm$ SD). $\varepsilon(1C)$ uses $\sigma_{1C}=\SigmaOneC$ (ideal add/remove $\varepsilon=1.0$); $\varepsilon(2C)$ uses $\sigma_{2C}=\SigmaTwoC$ (ideal replace-one $\varepsilon=1.0$).}
\label{tab:core10seed}
\setlength{\tabcolsep}{4.5pt}
\begin{tabular}{@{}lcccccc@{}}
\toprule
& \multicolumn{3}{c}{Add/Remove Adjacency ($b$ vs.\ $b-1$)} & \multicolumn{3}{c}{Replace-One Adjacency ($b$ vs.\ $b$)} \\
\cmidrule(lr){2-4}\cmidrule(lr){5-7}
Mode ($H_{\mathrm{buf}}$) & Other$/C$ & $R_{\mathrm{hidden}}/C$ & $\varepsilon_{\mathrm{joint}}(1C)$ & Other$/C$ & $R_{\mathrm{hidden}}/C$ & $\varepsilon_{\mathrm{joint}}(2C)$ \\
\midrule
BF16 stateless & $\CoreARBFOtherMean \pm \CoreARBFOtherStd$ & $\CoreARBFRHidMean \pm \CoreARBFRHidStd$ & \CoreARBFEpsOneC & $\CoreRepBFOtherMean \pm \CoreRepBFOtherStd$ & $\CoreRepBFRHidMean \pm \CoreRepBFRHidStd$ & \CoreRepBFEpsTwoC \\
FP8 \texttt{RowWise} (native) & $\CoreARFPRowOtherMean \pm \CoreARFPRowOtherStd$ & $\CoreARFPRowRHidMean \pm \CoreARFPRowRHidStd$ & \CoreARFPRowEpsOneC & $\CoreRepFPRowOtherMean \pm \CoreRepFPRowOtherStd$ & $\CoreRepFPRowRHidMean \pm \CoreRepFPRowRHidStd$ & \CoreRepFPRowEpsTwoC \\
NVFP4 \texttt{blk16}-only (native) & $\CoreARNVBlkOtherMean \pm \CoreARNVBlkOtherStd$ & $\CoreARNVBlkRHidMean \pm \CoreARNVBlkRHidStd$ & \CoreARNVBlkEpsOneC & $\CoreRepNVBlkOtherMean \pm \CoreRepNVBlkOtherStd$ & $\CoreRepNVBlkRHidMean \pm \CoreRepNVBlkRHidStd$ & \CoreRepNVBlkEpsTwoC \\
\midrule
FP8 current tensorwise & $\CoreARFPCurrOtherMean \pm \CoreARFPCurrOtherStd$ & $\CoreARFPCurrRHidMean \pm \CoreARFPCurrRHidStd$ & \CoreARFPCurrEpsOneC & $\CoreRepFPCurrOtherMean \pm \CoreRepFPCurrOtherStd$ & $\CoreRepFPCurrRHidMean \pm \CoreRepFPCurrRHidStd$ & \CoreRepFPCurrEpsTwoC \\
NVFP4 global current & $\CoreARNVCurrOtherMean \pm \CoreARNVCurrOtherStd$ & $\CoreARNVCurrRHidMean \pm \CoreARNVCurrRHidStd$ & \CoreARNVCurrEpsOneC & $\CoreRepNVCurrOtherMean \pm \CoreRepNVCurrOtherStd$ & $\CoreRepNVCurrRHidMean \pm \CoreRepNVCurrRHidStd$ & \CoreRepNVCurrEpsTwoC \\
\midrule
FP8 delayed ($16$) & $\CoreARFPDelSixteenOtherMean \pm \CoreARFPDelSixteenOtherStd$ & $\CoreARFPDelSixteenRHidMean \pm \CoreARFPDelSixteenRHidStd$ & \CoreARFPDelSixteenEpsOneC & $\CoreRepFPDelSixteenOtherMean \pm \CoreRepFPDelSixteenOtherStd$ & $\CoreRepFPDelSixteenRHidMean \pm \CoreRepFPDelSixteenRHidStd$ & \CoreRepFPDelSixteenEpsTwoC \\
FP8 delayed ($128$) & $\CoreARFPDelOneTwoEightOtherMean \pm \CoreARFPDelOneTwoEightOtherStd$ & $\CoreARFPDelOneTwoEightRHidMean \pm \CoreARFPDelOneTwoEightRHidStd$ & \CoreARFPDelOneTwoEightEpsOneC & $\CoreRepFPDelOneTwoEightOtherMean \pm \CoreRepFPDelOneTwoEightOtherStd$ & $\CoreRepFPDelOneTwoEightRHidMean \pm \CoreRepFPDelOneTwoEightRHidStd$ & \CoreRepFPDelOneTwoEightEpsTwoC \\
NVFP4 delayed ($16$) & $\CoreARNVDelSixteenOtherMean \pm \CoreARNVDelSixteenOtherStd$ & $\CoreARNVDelSixteenRHidMean \pm \CoreARNVDelSixteenRHidStd$ & \CoreARNVDelSixteenEpsOneC & $\CoreRepNVDelSixteenOtherMean \pm \CoreRepNVDelSixteenOtherStd$ & $\CoreRepNVDelSixteenRHidMean \pm \CoreRepNVDelSixteenRHidStd$ & \CoreRepNVDelSixteenEpsTwoC \\
NVFP4 delayed ($128$) & $\CoreARNVDelOneTwoEightOtherMean \pm \CoreARNVDelOneTwoEightOtherStd$ & $\CoreARNVDelOneTwoEightRHidMean \pm \CoreARNVDelOneTwoEightRHidStd$ & \CoreARNVDelOneTwoEightEpsOneC & $\CoreRepNVDelOneTwoEightOtherMean \pm \CoreRepNVDelOneTwoEightOtherStd$ & $\CoreRepNVDelOneTwoEightRHidMean \pm \CoreRepNVDelOneTwoEightRHidStd$ & \CoreRepNVDelOneTwoEightEpsTwoC \\
\bottomrule
\end{tabular}
\vspace{2pt}

{\scriptsize Paired seeds reuse identical outlier worlds and future batches; removing the benign record did not change the effective delayed scale trajectory in these 10 seeds, giving identical $R_{\mathrm{hidden}}/C$ across adjacencies while step-$0$ ($\Delta_0/C = \CoreARFPDelOneTwoEightDeltaZeroMean$ vs.\ $\CoreRepFPDelOneTwoEightDeltaZeroMean$ for FP8) and joint $\varepsilon$ differ.}
\end{table*}

\begin{figure*}[t]
\centering
\includegraphics[width=0.85\textwidth]{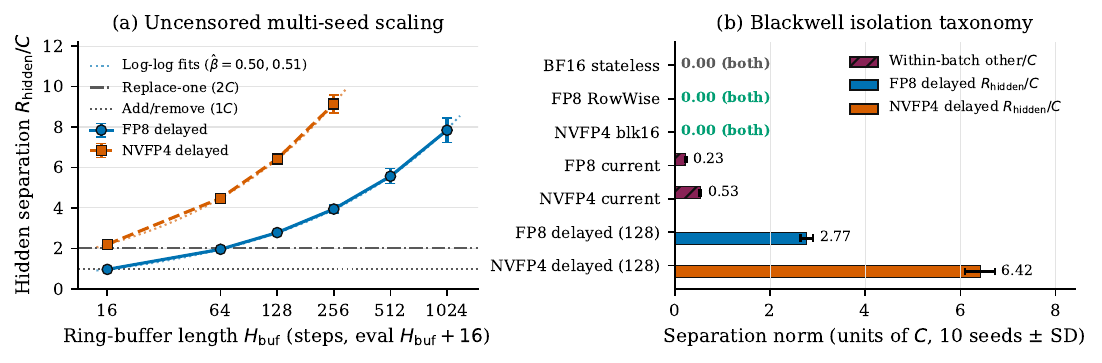}
\caption{Blackwell (\texttt{sm\_120}) linear-layer scaling and isolation. (a) Uncensored five-seed hidden separation $R_{\mathrm{hidden}}/C$ (evaluated through $H_{\mathrm{buf}}+16$ steps, post-eviction residual $0.0$) with descriptive log-log regression fits ($\hat\beta=\ScaleFPBeta$ for FP8, $\ScaleNVBeta$ for NVFP4). (b) Ten-seed add/remove isolation separating within-batch common-record coupling (hatched purple) from cross-step hidden separation (solid bars); stateless \texttt{RowWise} FP8 and pure \texttt{BlockWise1x16} NVFP4 measure $0.00$ on both channels.}
\label{fig:scaling}
\end{figure*}

Five-seed sweeps run through $H_{\mathrm{buf}}+16$ steps.
After eviction the residual is $\ScaleFPDelTenTwoFourEvict$ on all $\ScaleFPDelTenTwoFourNPost$ post-eviction steps at every length, including FP8 $H_{\mathrm{buf}}=1024$ and NVFP4 $256$.
Log-log slopes $\hat\beta=\ScaleFPBeta$ (FP8) and $\ScaleNVBeta$ (NVFP4) follow the $\sqrt{H_{\mathrm{buf}}}$ rate (Fig.~\ref{fig:scaling}a).
FP8 hidden separation reaches $\ScaleFPDelTenTwoFourRHid \pm \ScaleFPDelTenTwoFourRHidStd\,C$ at $H_{\mathrm{buf}}=1024$ ($\varepsilon_{\mathrm{joint}}(1C)=\ScaleFPDelTenTwoFourEpsOneC$, $\varepsilon_{\mathrm{joint}}(2C)=\ScaleFPDelTenTwoFourEpsTwoC$); NVFP4 delayed global scaling reaches $\ScaleNVDelTwoFiveSixRHid \pm \ScaleNVDelTwoFiveSixRHidStd\,C$ at $H_{\mathrm{buf}}=256$ ($\varepsilon_{\mathrm{joint}}(1C)=\ScaleNVDelTwoFiveSixEpsOneC$, $\varepsilon_{\mathrm{joint}}(2C)=\ScaleNVDelTwoFiveSixEpsTwoC$), a mean of $\ScaleNVOverFPRatio\times$ larger than FP8 across matched buffer lengths.
Only delayed modes carry cross-step separation, and only current-scaling modes couple common records (Fig.~\ref{fig:scaling}b).

\subsection{Shared-Trigger Subsampling, Outliers, and DP-Sanitized Scales}
\begin{figure*}[t]
\centering
\includegraphics[width=0.85\textwidth]{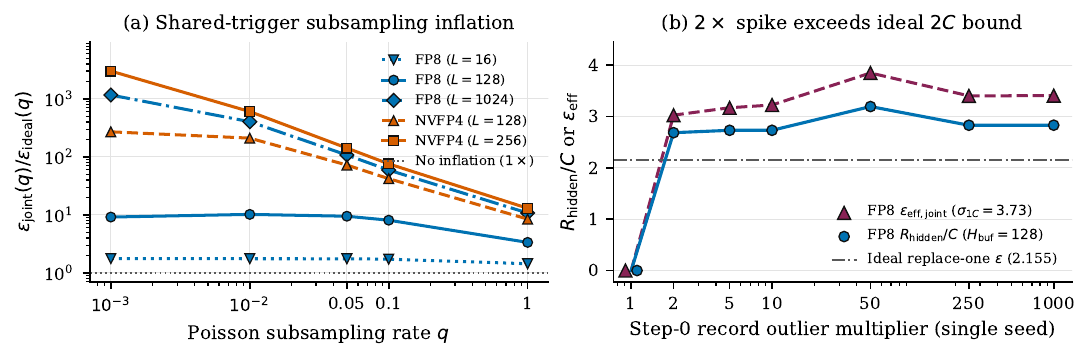}
\caption{Shared-trigger subsampling inflation and step-$0$ outlier sensitivity. (a) Per-seed Theorem~\ref{thm:poisson} privacy inflation $\varepsilon_{\mathrm{joint}}(q)/\varepsilon_{\mathrm{ideal}}(q)$ across Poisson rates $q$ ($\delta=10^{-5}$). (b) Single-seed replace-one outlier-multiplier sweep for FP8 delayed scaling ($H_{\mathrm{buf}}=128$, $H=128$); overlapping $1\times$ control markers are offset horizontally for visibility without altering data values.}
\label{fig:poisson}
\end{figure*}

Applying Theorem~\ref{thm:poisson} per seed to the measured step norms gives the subsampled $\varepsilon$ in Fig.~\ref{fig:poisson}a; all ratios compare seed means.
At $q=0.01$ ($\delta=10^{-5}$), ideal single-step add/remove subsampling lowers $\varepsilon$ from $1.0$ to $\PoisFPDelTenTwoFourQOnePctIdeal$; FP8 delayed scaling ($L=1024$) inflates mean $\varepsilon_{\mathrm{joint}}(q)$ to $\PoisFPDelTenTwoFourQOnePctJoint$ ($\PoisFPDelTenTwoFourQOnePctRatio\times$, order-$2$ RDP ratio $\PoisFPDelTenTwoFourQOnePctRDPActRatio\times$ against the measured per-step independent comparator and $\PoisFPDelTenTwoFourQOnePctRDPEqRatio\times$ against the equal-energy extremum), and NVFP4 delayed scaling ($L=256$) inflates it to $\PoisNVDelTwoFiveSixQOnePctJoint$ ($\PoisNVDelTwoFiveSixQOnePctRatio\times$, measured per-step RDP ratio $\PoisNVDelTwoFiveSixQOnePctRDPActRatio\times$).
In a single-seed replace-one multiplier sweep on FP8 delayed scaling ($H_{\mathrm{buf}}=128$, Fig.~\ref{fig:poisson}b), a $2\times$ single-record spike already yields $R_{\mathrm{hidden}}/C = \OutlierTwoRHid$ and $\varepsilon_{\mathrm{joint}}(1C) = \OutlierTwoEps$, above the ideal replace-one ceiling ($\EpsReplaceIdealAtOneC$).

We apply Theorem~\ref{thm:dp_scale} on Blackwell with scale-only analytic Gaussian accounting ($T=128$, $\delta=10^{-5}$, worst-case sensitivity $\sqrt{128}\Delta_2 A$, $[a_{\min}, a_{\max}] = [0.5, 512.0]$, $\Delta_2 A = \DPScaleDLog$, 5 seeds).
Because $\Delta_2 A$ has no $1/b$ attenuation across $T=128$ steps, allocating $\varepsilon_{\mathrm{scale}} = 1.0$ requires per-step log-space noise $\sigma_{\log} = \DPScaleSigOne$ (and $\sigma_{\log} = \DPScaleSigFive$ even at $\varepsilon_{\mathrm{scale}} = 5.0$).
For a full 16-entry buffer with clamped maxima $a_1,\dots,a_{16}$, the ceiling probability $1 - \prod_{i=1}^{16}\Phi(\log(a_{\max}/a_i)/\sigma_{\log})$ approaches $1 - 2^{-16}$ whenever $\sigma_{\log} \gg \log(a_{\max}/a_i)$, driving the buffer toward $a_{\max}=512.0$ (observed relative gradient error $\DPScaleDPErr$, underflow fraction $\DPScaleUflow$).
Stateless native \texttt{RowWise} FP8 pays $\varepsilon_{\mathrm{scale}} = 0.0$, achieves slightly lower observed relative gradient error ($\DPScaleRowErr$), and requires no prior $a_{\max}$ bound.

\subsection{AMP GradScaler and Four-Layer Qwen2 Audits}
\begin{figure*}[t]
\centering
\includegraphics[width=0.85\textwidth]{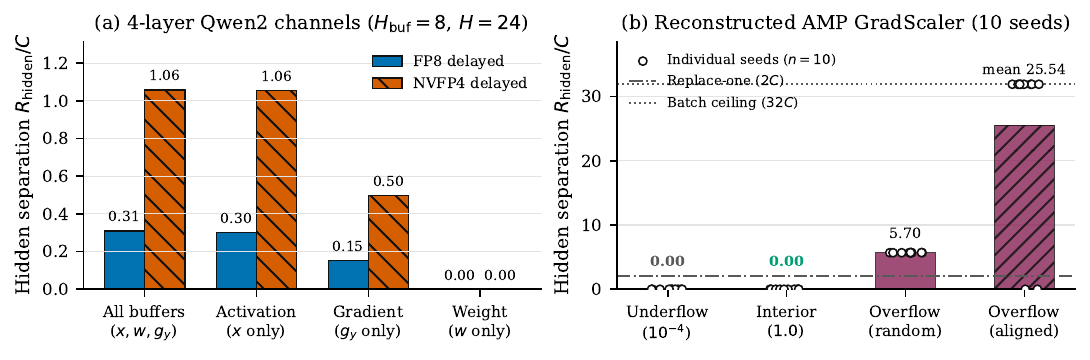}
\caption{Four-layer Qwen2 channel ablation and reconstructed AMP \texttt{GradScaler}. (a) Channel ablation ($H_{\mathrm{buf}}=8$, $H=24$, coordinate outlier) confirms weight-only buffers remain $0.00$ while both activation and gradient buffers persist through step~$24$ ($3H_{\mathrm{buf}}$). (b) Reconstructed per-example AMP \texttt{GradScaler} across 10 seeds (mean bars with individual seed circles overlaid); aligned overflow skips in $\GSOverflowAlignedSeedsSkip/10$ seeds ($\mathrm{SD}=\GSOverflowAlignedRHidStd\,C$).}
\label{fig:cascade}
\end{figure*}

In our reconstructed per-example AMP \texttt{GradScaler} protocol (real PyTorch \texttt{GradScaler} overflow detection paired with manually unscaled FP16 per-example gradients, 10 seeds, $b=32$, Fig.~\ref{fig:cascade}b), both the interior normal ($1.0$) and $10^{-4}$ regimes yield $R_{\mathrm{hidden}}/C = \GSInteriorRHid$.
A separate aggregate-gradient AMP backward implementation showed a $1.86\times 10^{-9}\,C$ perturbation at $10^{-4}$, illustrating that underflow depends on the exact accumulation and unscaling path.
Large separations arise when neighboring scaler states ($32768$ vs.\ $65536$ after step-$0$ halving) take different overflow branches: under zero-mean Gaussian release on skipped steps, random batches yield $R_{\mathrm{hidden}}/C = \GSOverflowRandRHid \pm \GSOverflowRandRHidStd$ ($\GSOverflowRandSeedsSkip/10$ seeds skipping, $\varepsilon_{\mathrm{hidden}}(1C)=\GSOverflowRandEpsOneC$, $\varepsilon_{\mathrm{hidden}}(2C)=\GSOverflowRandEpsTwoC$), and aligned batches yield $\GSOverflowAlignedRHid \pm \GSOverflowAlignedRHidStd$ ($\GSOverflowAlignedSeedsSkip/10$ seeds skipping, $\varepsilon_{\mathrm{hidden}}(1C)=\GSOverflowAlignedEpsOneC$, $\varepsilon_{\mathrm{hidden}}(2C)=\GSOverflowAlignedEpsTwoC$).
If an implementation instead omits the noisy step entirely or exposes the skip event, the skip branch becomes a data-dependent atom outside Gaussian accounting.

To test multi-layer propagation in Transformers, we wrap all 28 attention and MLP projections of a 4-layer Qwen2 LoRA model (\texttt{hidden=64}, $r=16$, $H_{\mathrm{buf}}=8$, horizon $H=24=3H_{\mathrm{buf}}$) using FP32 per-example clipping verified finite and within $1.0001\,C$.
In a 2-layer smoke test, uniform embedding scaling gave $R_{\mathrm{hidden}}=0.000$, consistent with \texttt{RMSNorm} damping.
In the 4-layer model, coordinate outliers and a discrete input-label canary (token~$7$ inputs with token~$200$ labels, no embedding hook) both leak through at least $3H_{\mathrm{buf}}=24$ steps.
The canary gives $R_{\mathrm{hidden}}/C = \TinyCanFPDelRHid$ (last nonzero step $\TinyCanFPDelLastNz/8$) under FP8 delayed scaling and $\TinyCanNVDelRHid$ (last nonzero step $\TinyCanNVDelLastNz/8$) under NVFP4 delayed scaling.
BF16, \texttt{RowWise} FP8, and block-local NVFP4 stay at $0.000$.
Channel ablation under coordinate outliers (Fig.~\ref{fig:cascade}a) confirms Theorem~\ref{thm:isolation}: weight-only delayed buffers yield $\TinyFPWOnlyRHid$ (FP8) and $\TinyNVWOnlyRHid$ (NVFP4), activation-only buffers yield $\TinyFPXOnlyRHid$ (FP8) and $\TinyNVXOnlyRHid$ (NVFP4) through step~$24$, and gradient-only buffers yield $\TinyFPGyOnlyRHid$ ($\TinyFPGyNz/24$ nonzero steps) in FP8 and $\TinyNVGyOnlyRHid$ in NVFP4.
Because joint replacement separation on this 4-layer model stays below $2C$ ($\TinyFPAllRJoint\,C$ for FP8, $\TinyNVAllRJoint\,C$ for NVFP4), these runs establish multi-layer channel persistence beyond $H_{\mathrm{buf}}$ rather than a $2C$ violation.

Sweeping fixed public global scales $g_{\mathrm{const}} \in [2^{-6}, 16]$ for native block-local NVFP4 on the 4-layer model measures $\GConstMaxOther$ step-$0$ common-record coupling at every scale, with minimum random-init NLL gap $\GConstBestGap$ and logit error $\GConstBestLogitErr$ at $g_{\mathrm{const}}=\GConstBestVal$.
In a 20-trial adaptive DP-SGD pilot ($\mathrm{lr}=0.05$, $\sigma_{1C}$, 20 independent noisy trajectories per world and condition) evaluating a template-based future-only linear matched-filter attack, future-only AUC was $\TinyMiaRetainedAUC$ with retained buffers versus $\TinyMiaResetAUC$ after buffer reset ($S_1^W = S_1^{W'}$), with final-parameter AUCs $\TinyMiaFinRetAUC$ versus $\TinyMiaFinResetAUC$ ($\Delta=\TinyMiaFinDeltaAUC$).
The retained-minus-reset difference is not significant ($\Delta\operatorname{AUC}=\TinyMiaDeltaAUC$, exact two-sided $p=\TinyMiaPVal$).
The pilot shows that the buffer-reset protocol runs end to end; it does not detect leakage at this scale.

\section{Full 28-Layer Qwen2.5-7B-Instruct Real-Text Evaluation}

We scale the Blackwell audit to pretrained 28-layer \texttt{Qwen2.5-7B-Instruct}~\cite{qwen2025qwen25} wrapping all $\QSevenNumLayers$ attention and MLP projections (\texttt{q/k/v/o\_proj}, \texttt{gate/up/down\_proj}) with rank-$16$ LoRA adapters ($40.37\mathrm{M}$ trainable FP32 parameters, exact FP32 per-example clipping verified finite and within $1.0001\,C$).
Because base weights $W_0$ remain frozen during LoRA fine-tuning, pre-quantizing $(W_0, W_0^\top)$ and caching the frozen weight maxima once per mode preserves numerical equivalence while avoiding per-step host synchronization and redundant frozen-weight reductions.
Experiments use two natural-language corpora: WikiText-2~\cite{merity2017pointer} (contiguous 128-token blocks concatenated from non-empty paragraphs) and MedMCQA~\cite{pal2022medmcqa} (the first qualifying medical question-and-explanation records of at least 128 tokens, truncated to length 128).

\subsection{Natural-Text Depth Cascades Break \texorpdfstring{$2C$}{2C} Without Synthetic Outliers}
Scanning 256 ordinary records across all $\QSevenNumLayers$ projections reveals massive baseline activations~\cite{sun2024massive} with median record \texttt{amax} $\QSevenWTMedAmax$ (max $\QSevenWTMaxAmax$, $\QSevenWTAmaxRatio\times$ median) on WikiText-2 and median $\QSevenMedMedAmax$ (max $\QSevenMedMaxAmax$, $\QSevenMedAmaxRatio\times$ median) on MedMCQA.
We run counterfactual isolation at $H_{\mathrm{buf}}=32$ over horizon $H=96=3H_{\mathrm{buf}}$ ($b=4$, $C=1.0$) with 4 warmup batches in the full 7-mode matrix and a companion 32-batch full-warmup robustness audit that flushes all initial sentinel entries ($1.0$) before step~$0$.
Triggers cover identical-world determinism nulls (\texttt{null\_same}, verified across both WikiText-2 and MedMCQA), one deterministic ordinary-record replacement per corpus (\texttt{natural\_random}: replacing the median-ranked record with $(\mathrm{med\_idx}+17)\bmod 256$, i.e., block $254 \to 15$ on WikiText-2 and item $11 \to 28$ on MedMCQA), replacing the median-\texttt{amax} record with the naturally highest-\texttt{amax} record (\texttt{natural\_high\_amax}), and assigning value $50$ to a single embedding coordinate (\texttt{coord\_outlier}).

All five modes tested on \texttt{null\_same} return $0.000$ across all 96 steps on both WikiText-2 (4-batch warmup) and MedMCQA (32-batch warmup).
Across both corpora and all triggers, stateless BF16, native FP8 \texttt{RowWise}, and fixed-public-global-scale NVFP4 (invoking the two-level kernel with fixed public $g_{\mathrm{const}}=0.25$) measure $0.000$ within-batch common-record coupling and $0.000$ cross-step hidden separation, keeping $R_{\mathrm{joint}} \le \QSevenWTHighFPRowRJoint\,C < 2C$ (Table~\ref{tab:qwen7b_audit}).
Stateless per-tensor current scaling eliminates cross-step memory ($R_{\mathrm{hidden}}=0.000$) while coupling the three unchanged records in the step-$0$ minibatch under \texttt{natural\_random}: $\mathrm{Other}/C = \QSevenWTRandFPCurrOther$ (FP8) and $\QSevenWTRandNVCurrOther$ (NVFP4) on WikiText-2, and $\QSevenMedRandFPCurrOther$ and $\QSevenMedRandNVCurrOther$ on MedMCQA.

\begin{figure*}[t]
\centering
\includegraphics[width=0.85\textwidth]{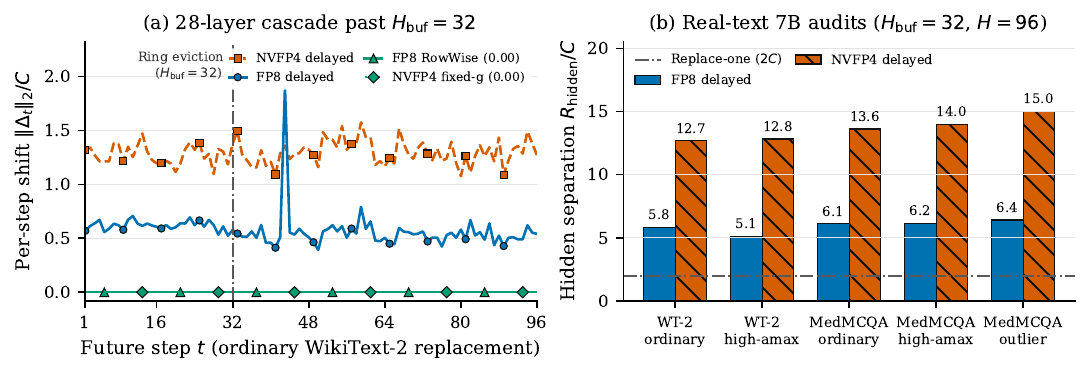}
\caption{Full 28-layer \texttt{Qwen2.5-7B-Instruct} real-text counterfactual audits ($H_{\mathrm{buf}}=32$, 4-batch warmup, $H=96$). (a) Per-step gradient shift $\|\Delta_t\|_2/C$ under deterministic ordinary WikiText-2 replacement (\texttt{natural\_random}); multi-layer cascades remain nonzero past nominal ring eviction at $t=32$ through step~$96$, while stateless \texttt{RowWise} FP8 and fixed-$g$ NVFP4 remain $0.00$ (plotted with alternating marker phases so both zero series remain visible). (b) Cross-corpus hidden separation $R_{\mathrm{hidden}}/C$ across WikiText-2 and MedMCQA triggers; every delayed-scaling condition exceeds the $2C$ replace-one bound by $2.5\times$ to $7.5\times$.}
\label{fig:qwen7b_cascade}
\end{figure*}

Under delayed scaling, this deterministic ordinary-record replacement (\texttt{natural\_random}) breaks the $2C$ replace-one bound and remains nonzero through all $96=3H_{\mathrm{buf}}$ steps (Fig.~\ref{fig:qwen7b_cascade}a--b).
On WikiText-2 \texttt{natural\_random} (4-batch warmup), FP8 delayed scaling reaches $R_{\mathrm{hidden}}/C = \QSevenWTRandFPDelRHid$ ($\varepsilon_{\mathrm{joint}}(1C)=\QSevenWTRandFPDelEpsOneC$, $\varepsilon_{\mathrm{joint}}(2C)=\QSevenWTRandFPDelEpsTwoC$), and NVFP4 delayed scaling reaches $R_{\mathrm{hidden}}/C = \QSevenWTRandNVDelRHid$ ($\varepsilon_{\mathrm{joint}}(1C)=\QSevenWTRandNVDelEpsOneC$, $\varepsilon_{\mathrm{joint}}(2C)=\QSevenWTRandNVDelEpsTwoC$).
MedMCQA \texttt{natural\_random} reaches $R_{\mathrm{hidden}}/C = \QSevenMedRandFPDelRHid$ ($\varepsilon_{\mathrm{joint}}(2C)=\QSevenMedRandFPDelEpsTwoC$) for FP8 delayed and $\QSevenMedRandNVDelRHid$ ($\varepsilon_{\mathrm{joint}}(2C)=\QSevenMedRandNVDelEpsTwoC$) for NVFP4 delayed, rising under \texttt{natural\_high\_amax} ($\QSevenMedHighNVDelRHid\,C$) and \texttt{coord\_outlier} ($\QSevenMedOutNVDelRHid\,C$).
A single linear layer returns to $0.0$ at step $H_{\mathrm{buf}}+1$; the 28-layer model does not.
On WikiText-2 FP8, successive 32-step window means are $\QSevenStepWinFPOne \to \QSevenStepWinFPTwo \to \QSevenStepWinFPThree\,C$, and post-eviction means are $\QSevenStepMeanFPPost\,C$ (FP8) and $\QSevenStepMeanNVPost\,C$ (NVFP4).
A likely cause is the chain of $112$ sequential quantized stages: shifted maxima in early layers enter deeper buffers before the original entry is evicted.

Because 4-batch warmup leaves 28 initial $1.0$ entries in each 32-slot ring, backward-gradient-only (\texttt{gy\_only}) leakage on WikiText-2 \texttt{natural\_high\_amax} was masked until step~28 ($\QSevenWTChFPDelGyOnlyRHid\,C$ FP8, $\QSevenWTChNVDelGyOnlyRHid\,C$ NVFP4 over 69/96 steps), while \texttt{x\_only} carried $\QSevenWTChFPDelXOnlyRHid\,C$ and $\QSevenWTChNVDelXOnlyRHid\,C$ and cached frozen weights (\texttt{w\_only}) gave $\QSevenWTChFPDelWOnlyRHid$.
Full 32-batch warmup removes all sentinel entries.
It also shifts the evaluation stream by 112 records, so this run tests full rings on a new stream, not warmup length alone.
\texttt{gy\_only} leakage then starts at step~$1$ and covers $96/96$ steps ($\QSevenFWWTGyFPDelRHid\,C$ FP8, $\QSevenFWWTGyNVDelRHid\,C$ NVFP4).
Under \texttt{natural\_random}, every future shift is nonzero and the 96-step separation exceeds $2C$ on both corpora (WikiText-2: $\QSevenFWWTFPDelRHid\,C$, $\varepsilon_{\mathrm{joint}}(2C)=\QSevenFWWTFPDelEpsTwoC$ FP8; $\QSevenFWWTNVDelRHid\,C$, $\varepsilon_{\mathrm{joint}}(2C)=\QSevenFWWTNVDelEpsTwoC$ NVFP4; MedMCQA: $\QSevenFWMedFPDelRHid\,C$, $\varepsilon_{\mathrm{joint}}(2C)=\QSevenFWMedFPDelEpsTwoC$ FP8; $\QSevenFWMedNVDelRHid\,C$, $\varepsilon_{\mathrm{joint}}(2C)=\QSevenFWMedNVDelEpsTwoC$ NVFP4).
\texttt{RowWise} FP8 and fixed-$g$ NVFP4 stay at $0.000$.

\begin{table*}[t]
\centering
\caption{Full 28-layer \texttt{Qwen2.5-7B-Instruct} (\QSevenNumLayers{} LoRA projections) counterfactual isolation on real WikiText-2 and MedMCQA corpora ($H_{\mathrm{buf}}=32$, 4-batch warmup, $H=96=3H_{\mathrm{buf}}$, $b=4$, $C=1.0$; fixed public $g_{\mathrm{const}}=0.25$ for NVFP4). One deterministic ordinary-record replacement (\texttt{natural\_random}) violates replace-one $\varepsilon(2C)=1.0$ without synthetic outliers.}
\label{tab:qwen7b_audit}
\setlength{\tabcolsep}{3.8pt}
\begin{tabular}{@{}lcccccccc@{}}
\toprule
& \multicolumn{4}{c}{WikiText-2 (\texttt{natural\_random})} & \multicolumn{4}{c}{MedMCQA (\texttt{natural\_random})} \\
\cmidrule(lr){2-5}\cmidrule(lr){6-9}
Mode & Other$/C$ & $R_{\mathrm{hidden}}/C$ & Last nz ($/H_{\mathrm{buf}}$) & $\varepsilon_{\mathrm{joint}}(2C)$ & Other$/C$ & $R_{\mathrm{hidden}}/C$ & Last nz ($/H_{\mathrm{buf}}$) & $\varepsilon_{\mathrm{joint}}(2C)$ \\
\midrule
BF16 stateless & \QSevenWTRandBFOther & \QSevenWTRandBFRHid & \QSevenWTRandBFLastNz/32 & \QSevenWTRandBFEpsTwoC & \QSevenMedRandBFOther & \QSevenMedRandBFRHid & \QSevenMedRandBFLastNz/32 & \QSevenMedRandBFEpsTwoC \\
FP8 \texttt{RowWise} (native) & \QSevenWTRandFPRowOther & \QSevenWTRandFPRowRHid & \QSevenWTRandFPRowLastNz/32 & \QSevenWTRandFPRowEpsTwoC & \QSevenMedRandFPRowOther & \QSevenMedRandFPRowRHid & \QSevenMedRandFPRowLastNz/32 & \QSevenMedRandFPRowEpsTwoC \\
NVFP4 fixed-$g$ (native) & \QSevenWTRandNVBlkOther & \QSevenWTRandNVBlkRHid & \QSevenWTRandNVBlkLastNz/32 & \QSevenWTRandNVBlkEpsTwoC & \QSevenMedRandNVBlkOther & \QSevenMedRandNVBlkRHid & \QSevenMedRandNVBlkLastNz/32 & \QSevenMedRandNVBlkEpsTwoC \\
\midrule
FP8 current tensorwise & \QSevenWTRandFPCurrOther & \QSevenWTRandFPCurrRHid & \QSevenWTRandFPCurrLastNz/32 & \QSevenWTRandFPCurrEpsTwoC & \QSevenMedRandFPCurrOther & \QSevenMedRandFPCurrRHid & \QSevenMedRandFPCurrLastNz/32 & \QSevenMedRandFPCurrEpsTwoC \\
NVFP4 global current & \QSevenWTRandNVCurrOther & \QSevenWTRandNVCurrRHid & \QSevenWTRandNVCurrLastNz/32 & \QSevenWTRandNVCurrEpsTwoC & \QSevenMedRandNVCurrOther & \QSevenMedRandNVCurrRHid & \QSevenMedRandNVCurrLastNz/32 & \QSevenMedRandNVCurrEpsTwoC \\
\midrule
FP8 delayed ($32$) & \QSevenWTRandFPDelOther & \QSevenWTRandFPDelRHid & \QSevenWTRandFPDelLastNz/32 & \QSevenWTRandFPDelEpsTwoC & \QSevenMedRandFPDelOther & \QSevenMedRandFPDelRHid & \QSevenMedRandFPDelLastNz/32 & \QSevenMedRandFPDelEpsTwoC \\
NVFP4 delayed ($32$) & \QSevenWTRandNVDelOther & \QSevenWTRandNVDelRHid & \QSevenWTRandNVDelLastNz/32 & \QSevenWTRandNVDelEpsTwoC & \QSevenMedRandNVDelOther & \QSevenMedRandNVDelRHid & \QSevenMedRandNVDelLastNz/32 & \QSevenMedRandNVDelEpsTwoC \\
\bottomrule
\end{tabular}
\end{table*}

\subsection{Pretrained Perplexity, Throughput, and Noise-Matched Utility}
We evaluate pretrained WikiText-2 validation perplexity (16 held-out validation batches, $b=4$, $T=128$; delayed warmup and NVFP4 $g_{\mathrm{const}}$ selection use 4 disjoint training batches with buffer updates disabled during validation), idle-Blackwell CUDA-event fwd+bwd+clip throughput at matched $H_{\mathrm{buf}}=32$ (excluding noise generation and optimizer steps, 20 timed steps after 8 warmups with cached frozen weight maxima), and controlled noise-matched DP-AdamW fine-tuning on 320 qualifying MedMCQA records (80 steps, $b=4$, $\mathrm{lr}=5\times 10^{-4}$, single shared noise seed, 4-batch warmup with frozen validation state).
All fine-tuning runs use nominal single-step add/remove Gaussian targets ($\sigma=\QSevenFTSigThree$ for nominal $\varepsilon=3$, $\sigma=\QSevenFTSigEight$ for nominal $\varepsilon=8$, and $\sigma=0$ for $\varepsilon=\infty$ at $\delta=10^{-5}$).
The loader packs records consecutively, reuses noise seeds, and logs un-noised diagnostics, so these fine-tuning runs carry no end-to-end DP guarantee.

On held-out WikiText-2 validation (Table~\ref{tab:qwen7b_pareto}), stateless native FP8 \texttt{RowWise} attains perplexity $\QSevenPplFPRow$ ($\QSevenPplDeltaFPRow$ vs.\ BF16 $\QSevenPplBF$), outperforming delayed FP8 ($\QSevenPplFPDel$, $\QSevenPplDeltaFPDel$) while running $\QSevenRowVsDelPct\%$ faster in CUDA-event fwd+bwd+clip timing ($\QSevenBenchFPRowTokS$ vs.\ $\QSevenBenchFPDelTokS$\,tok/s; $\QSevenBenchFPRowMs \pm \QSevenBenchFPRowMsStd$\,ms vs.\ $\QSevenBenchFPDelMs \pm \QSevenBenchFPDelMsStd$\,ms; peak VRAM $\QSevenBenchFPRowVram$\,GB).
On the disjoint training calibration batches, fixed-public-global-scale NVFP4 selects $g_{\mathrm{const}}=\QSevenBestNVG$ (held-out validation perplexity $\QSevenPplNVBlkCal$, within $\QSevenPplNVCalGap$ of two-level delayed NVFP4 $\QSevenPplNVDel$) inside a flat basin over $[0.0625, 1.0]$ ($\QSevenPplNVBlkBest$ at $g_{\mathrm{const}}=0.25$, within $\QSevenPplNVGap$, and $\QSevenPplNVBlkOne$ at single-level $g_{\mathrm{const}}=1$), whereas $g_{\mathrm{const}} \ge 4$ collapses ($\QSevenPplNVBlkFour$).

\begin{figure*}[t]
\centering
\includegraphics[width=0.85\textwidth]{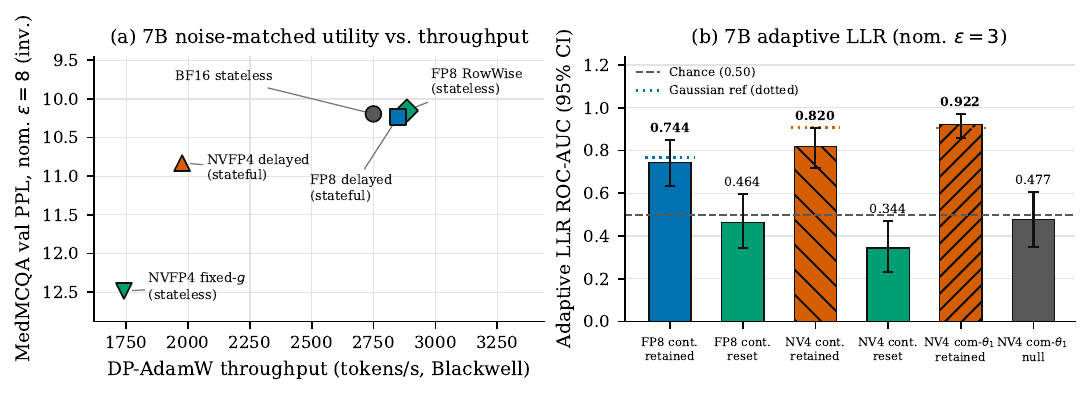}
\caption{28-layer \texttt{Qwen2.5-7B-Instruct} noise-matched utility trade-off and white-box adaptive LLR auditing. (a) MedMCQA validation perplexity at nominal $\varepsilon=8$ (inverted y-axis, higher is better) versus DP-AdamW throughput (single noise seed); frozen-audit privacy isolation is reported separately in Table~\ref{tab:qwen7b_audit}. (b) Adaptive LLR ROC-AUC (95\% independent-world bootstrap CIs, $n=40$ pairs per condition) on unperturbed WikiText-2 text at nominal replace-one $\varepsilon=3.0$ ($H_{\mathrm{buf}}=32$): conditional continuation auditing reaches $\QSevenFPMiaRetAUC$ (FP8, $H=24$, $p=\QSevenFPMiaRetP$) and $\QSevenMiaRetAUC$ (NVFP4, $H=16$, $p=\QSevenMiaRetP$) vs.\ buffer-reset $\QSevenFPMiaRstAUC$ and $\QSevenMiaRstAUC$, while strictly future-only common-$\theta_1$ full-warmup NVFP4 reaches $\QSevenCTMiaRetAUC$ ($p=\QSevenCTMiaRetP$) vs.\ matched-distribution null $\QSevenCTMiaRstAUC$.}
\label{fig:qwen7b_pareto_mia}
\end{figure*}

In noise-matched MedMCQA DP-AdamW fine-tuning (Table~\ref{tab:qwen7b_pareto}, Fig.~\ref{fig:qwen7b_pareto_mia}a), stateless FP8 \texttt{RowWise} attains lower perplexity and slightly higher throughput than delayed FP8 at both observed finite-budget operating points ($\QSevenFTThreeFPRowFinal$ vs.\ $\QSevenFTThreeFPDelFinal$ at nominal $\varepsilon=3$; $\QSevenFTEightFPRowFinal$ at $\QSevenFTEightFPRowTokS$\,tok/s vs.\ $\QSevenFTEightFPDelFinal$ at $\QSevenFTEightFPDelTokS$\,tok/s at nominal $\varepsilon=8$), while trailing delayed FP8 slightly in the un-noised run ($\QSevenFTInfFPRowFinal$ vs.\ $\QSevenFTInfFPDelFinal$, within $\QSevenFTInfRowGap$ of BF16 $\QSevenFTInfBFFinal$).
Fixed-public-scale NVFP4 ($g_{\mathrm{const}}=0.25$ shared across weights, activations, and backward gradients) improves modestly at nominal $\varepsilon=8$ ($\QSevenFTEightNVBlkInit \to \QSevenFTEightNVBlkFinal$) and diverges at $\varepsilon=\infty$ ($\QSevenFTInfNVBlkFinal$); we hypothesize that sharing one \texttt{E4M3} scale across forward activations (\texttt{amax} $\approx \QSevenMedMedAmax$) and smaller backward gradients degrades gradient dynamic range relative to \texttt{E8M0} (\texttt{MXFP4}).

\begin{table*}[t]
\centering
\caption{Pretrained 28-layer \texttt{Qwen2.5-7B-Instruct} WikiText-2 validation perplexity (disjoint train calibration), idle Blackwell CUDA-event fwd+bwd+clip throughput ($H_{\mathrm{buf}}=32$, $b=4$, $T=128$), and 80-step noise-matched MedMCQA DP-AdamW perplexity ($\mathrm{lr}=5\times 10^{-4}$, single noise seed; nominal single-step targets).}
\label{tab:qwen7b_pareto}
\setlength{\tabcolsep}{3.8pt}
\begin{tabular}{@{}lccccccc@{}}
\toprule
& WT-2 Val & Idle Fwd+Bwd+Clip & Peak VRAM & \multicolumn{3}{c}{MedMCQA DP-AdamW Final Val PPL} & MedMCQA FT \\
\cmidrule(lr){5-7}
Mode & PPL & (tok/s) & (GB) & nom.\ $\varepsilon=3$ & nom.\ $\varepsilon=8$ & $\varepsilon=\infty$ & (tok/s, $\varepsilon=8$) \\
\midrule
BF16 stateless & \QSevenPplBF & \QSevenBenchBFTokS & \QSevenBenchBFVram & \QSevenFTThreeBFFinal & \QSevenFTEightBFFinal & \QSevenFTInfBFFinal & \QSevenFTEightBFTokS \\
FP8 \texttt{RowWise} (native) & \QSevenPplFPRow & \QSevenBenchFPRowTokS & \QSevenBenchFPRowVram & \QSevenFTThreeFPRowFinal & \QSevenFTEightFPRowFinal & \QSevenFTInfFPRowFinal & \QSevenFTEightFPRowTokS \\
NVFP4 fixed-$g$ ($g=0.25^\dagger$) & \QSevenPplNVBlkBest & \QSevenBenchNVBlkTokS & \QSevenBenchNVBlkVram & \QSevenFTThreeNVBlkFinal & \QSevenFTEightNVBlkFinal & \QSevenFTInfNVBlkFinal & \QSevenFTEightNVBlkTokS \\
\midrule
FP8 delayed ($32$) & \QSevenPplFPDel & \QSevenBenchFPDelTokS & \QSevenBenchFPDelVram & \QSevenFTThreeFPDelFinal & \QSevenFTEightFPDelFinal & \QSevenFTInfFPDelFinal & \QSevenFTEightFPDelTokS \\
NVFP4 delayed ($32$) & \QSevenPplNVDel & \QSevenBenchNVDelTokS & \QSevenBenchNVDelVram & \QSevenFTThreeNVDelFinal & \QSevenFTEightNVDelFinal & \QSevenFTInfNVDelFinal & \QSevenFTEightNVDelTokS \\
\bottomrule
\end{tabular}
\vspace{2pt}

{\scriptsize $^\dagger$Idle benchmark evaluates disjoint-calibration-selected $g=\QSevenBestNVG$ (WT-2 val PPL $\QSevenPplNVBlkCal$); fine-tuning uses $g=0.25$ (WT-2 val PPL $\QSevenPplNVBlkBest$).}
\end{table*}

\subsection{White-Box Conditional Continuation and Common-\texorpdfstring{$\theta_1$}{theta1} Adaptive Auditing}
To test exploitability during live noisy weight updates on 28-layer \texttt{Qwen2.5-7B-Instruct}, we run adaptive DP-SGD ($\mathrm{lr}=10^{-4}$, $H_{\mathrm{buf}}=32$) on unperturbed WikiText-2 text (\texttt{natural\_high\_amax}) at the nominal single-step replace-one calibration for $\varepsilon=3.0$ ($\delta=10^{-5}$, $\sigma=\QSevenMiaSigma$).
In a preliminary static-template test ($n=50$ trial pairs, $H=24$) precomputed along the noiseless trajectory, retained and buffer-reset AUCs are nearly indistinguishable ($\QSevenFPStaticMiaRetAUC$ vs.\ $\QSevenFPStaticMiaRstAUC$, $\Delta=\QSevenFPStaticMiaDeltaAUC$ for FP8; $\QSevenStaticMiaRetAUC$ vs.\ $\QSevenStaticMiaRstAUC$, $\Delta=\QSevenStaticMiaDeltaAUC$ for NVFP4).
A 5-seed step-1 rotation diagnostic evaluating both clean shadow states at $\theta_0$ is consistent with sensitivity of the buffer-induced gradient contrast to noisy parameter updates: although live hidden separation at noisy weights $\theta_1$ remains intact (FP8 clean $\QSevenDiagFPClean\,C$ vs.\ noisy $\QSevenDiagFPNoisy \pm \QSevenDiagFPNoisyStd\,C$; NVFP4 clean $\QSevenDiagNVClean\,C$ vs.\ noisy $\QSevenDiagNVNoisy \pm \QSevenDiagNVNoisyStd\,C$), $40.37\mathrm{M}$-dimensional Gaussian updates rotate the difference vector nearly orthogonally to the $\theta_0$ direction (FP8 $\cos = \QSevenDiagFPCos \pm \QSevenDiagFPCosStd$; NVFP4 $\cos = \QSevenDiagNVCos \pm \QSevenDiagNVCosStd$).

Under white-box DP auditing~\cite{nasr2021adversary,nasr2023tight}, the auditor knows both candidate records, initialization, warmup, future minibatches, and optimizer, and observes released iterates $\theta_1,\dots,\theta_H$ and noisy releases $Y_1,\dots,Y_H$.
Propagating deterministic shadow states $S_t^W$ and $S_t^{W'}$ at each observed $\theta_t$ yields the conditional continuation log-likelihood ratio:
\begin{equation}
  \Lambda_{\mathrm{adapt}} = \sum_{t=1}^H \frac{1}{\tau^2}\bigl\langle \mu_t^W - \mu_t^{W'},\, Y_t - \tfrac{1}{2}(\mu_t^W + \mu_t^{W'}) \bigr\rangle,
  \label{eq:adapt_llr}
\end{equation}
where $\mu_t^W = G_t(\theta_t, S_t^W, \mathcal{B}_t)$ and $\mu_t^{W'} = G_t(\theta_t, S_t^{W'}, \mathcal{B}_t)$.
Because $\theta_1 = \theta_0 - (\eta/b)Y_0$ reflects step~$0$ in ideal arithmetic even though~\eqref{eq:adapt_llr} omits the step-$0$ likelihood term, we evaluate two regimes.
Each uses $n=40$ independent world-$W$/world-$W'$ pairs with independent Gaussian draws across worlds, paired draws for retained and reset runs within world $W$, and independent-world bootstrap 95\% CIs.

First, in \emph{white-box conditional continuation auditing} (world-specific $\theta_1$, 4-batch warmup, Fig.~\ref{fig:qwen7b_pareto_mia}b), native FP8 delayed scaling ($H=24$, live separation $\QSevenFPMiaLiveRHid \pm \QSevenFPMiaLiveRHidStd\,C$, $\mu_{\mathrm{live}}=\QSevenFPMiaMuLive$, heuristic Gaussian reference $\QSevenFPMiaTheoryAUC$) achieves ROC-AUC $\QSevenFPMiaRetAUC$ (95\% CI $[\QSevenFPMiaRetCILo, \QSevenFPMiaRetCIHi]$, empirical balanced accuracy $\QSevenFPMiaRetAcc\%$ at threshold zero, one-sided Mann--Whitney $p=\QSevenFPMiaRetP$) versus buffer-reset $\QSevenFPMiaRstAUC$ (95\% CI $[\QSevenFPMiaRstCILo, \QSevenFPMiaRstCIHi]$, two-sided $p=\QSevenFPMiaRstPTwo$), giving $\Delta\operatorname{AUC}=\QSevenFPMiaDeltaAUC$ ($[\QSevenFPMiaDeltaCILo, \QSevenFPMiaDeltaCIHi]$) and paired within-$W$ score lift $\QSevenFPMiaPairedLift$ (heuristic reference $\QSevenFPMiaTheoryLift$, within-$W$ Wilcoxon $p=\QSevenFPMiaWilcoxonP$).
NVFP4 delayed scaling ($H=16$, live separation $\QSevenMiaLiveRHid \pm \QSevenMiaLiveRHidStd\,C$, $\mu_{\mathrm{live}}=\QSevenMiaMuLive$, reference $\QSevenMiaTheoryAUC$) achieves ROC-AUC $\QSevenMiaRetAUC$ (95\% CI $[\QSevenMiaRetCILo, \QSevenMiaRetCIHi]$, balanced accuracy $\QSevenMiaRetAcc\%$, $p=\QSevenMiaRetP$); its buffer-reset control falls below chance at $\QSevenMiaRstAUC$ ($[\QSevenMiaRstCILo, \QSevenMiaRstCIHi]$, two-sided $p=\QSevenMiaRstPTwo$), which reflects either sampling variation or residual step-$0$ iterate dependence under a fixed retained-mechanism discriminator ($\Delta\operatorname{AUC}=\QSevenMiaDeltaAUC$, $[\QSevenMiaDeltaCILo, \QSevenMiaDeltaCIHi]$; paired within-$W$ score lift $\QSevenMiaPairedLift$, heuristic reference $\QSevenMiaTheoryLift$, within-$W$ Wilcoxon $p=\QSevenMiaWilcoxonP$).

Second, to eliminate step-$0$ iterate dependence completely and test full 32-batch warmup, we run a \emph{strictly future-only common-$\theta_1$ audit} on NVFP4 delayed scaling ($H=16$, 32-batch warmup, $n=40$) where both worlds start at identical $\theta_1 = \theta_0$ and differ exclusively in $S_1^W$ versus $S_1^{W'}$ (Fig.~\ref{fig:qwen7b_pareto_mia}b).
Live separation remains $\QSevenCTMiaLiveRHid \pm \QSevenCTMiaLiveRHidStd\,C$ ($\mu_{\mathrm{live}}=\QSevenCTMiaMuLive$, reference $\QSevenCTMiaTheoryAUC$); the retained auditor attains ROC-AUC $\QSevenCTMiaRetAUC$ (95\% CI $[\QSevenCTMiaRetCILo, \QSevenCTMiaRetCIHi]$, balanced accuracy $\QSevenCTMiaRetAcc\%$, one-sided Mann--Whitney $p=\QSevenCTMiaRetP$), while the matched-distribution common-$(\theta_1, S_1^{W'})$ null control is statistically consistent with chance ($\QSevenCTMiaRstAUC$, 95\% CI $[\QSevenCTMiaRstCILo, \QSevenCTMiaRstCIHi]$, two-sided $p=\QSevenCTMiaRstPTwo$), yielding causal lift $\Delta\operatorname{AUC}=\QSevenCTMiaDeltaAUC$ ($[\QSevenCTMiaDeltaCILo, \QSevenCTMiaDeltaCIHi]$) and paired within-$W$ score lift $\QSevenCTMiaPairedLift$ (adaptive reference $\QSevenCTMiaTheoryLift$, within-$W$ Wilcoxon $p=\QSevenCTMiaWilcoxonP$).

\section{Limitations and Scope}
Our 28-layer adaptive auditing covers native FP8 delayed and NVFP4 delayed scaling on WikiText-2 under white-box iterate access ($n=40$ pairs per condition), with full 32-batch warmup and strictly future-only common-$\theta_1$ verification performed on NVFP4.
The adaptive AUCs measure distinguishability and buffer influence; they do not lower-bound the live $\varepsilon$.
Extending the online adaptive auditor to multi-epoch schedules, multi-seed utility sweeps, and strict black-box final-checkpoint-only adversaries remains open.
The 80-step MedMCQA fine-tuning runs serve only as noise-matched utility benchmarks; one-pass parallel composition would require fixed public record slots with zeroed absent entries, excluded public warmup, private randomness, exclusively privatized releases, and a historically isolated, record-local recipe.
The shared-scale NVFP4 configuration ($g_{\mathrm{const}}=0.25$) diverged during un-noised MedMCQA fine-tuning; separate public forward and backward scales and native \texttt{E8M0} microscaling (\texttt{MXFP4} on \texttt{sm\_100}) remain candidate mitigations requiring experimental evaluation.
Our analysis isolates cross-step numerical state and within-batch scale coupling.
Orthogonal single-step finite-precision hazards, such as Gaussian noise discretization~\cite{mironov2012significance}, clipping norm rounding~\cite{casacuberta2022widespread}, and non-associative parallel reductions, require separate auditing even under stateless recipes.

\section{Conclusion}
Unprivatized state in FP8 delayed scaling, delayed-global NVFP4, and FP16 dynamic loss scaling breaks the memoryless premise of DP-SGD accounting.
Hidden separation grows as $\Omega(\sqrt{H_{\mathrm{buf}}})$ in the constructive witness and on hardware, and persists through $3H_{\mathrm{buf}}$ steps in 28-layer \texttt{Qwen2.5-7B-Instruct} on real WikiText-2 and MedMCQA text.
At nominal replace-one $\varepsilon=3.0$, a white-box auditor reaches ROC-AUC $\QSevenFPMiaRetAUC$ (FP8 delayed), $\QSevenMiaRetAUC$ (NVFP4 delayed), and $\QSevenCTMiaRetAUC$ against a $\QSevenCTMiaRstAUC$ null (NVFP4, shared $\theta_1$).
Stateless per-tensor current scaling trades cross-step memory for within-batch common-record coupling, and DP-sanitized global log-maximum buffers collapse to a trivial ceiling under multi-step composition budgets.
Stateless native \texttt{RowWise} FP8 satisfies historical isolation and record locality at zero scale budget, measures $0.000$ on both channels in every audit, and matches or exceeds delayed FP8 in CUDA-event throughput and finite-budget noise-matched MedMCQA perplexity.

\section*{Use of AI Tools}
While preparing this manuscript, the author used Google Gemini, OpenAI GPT, and Anthropic Claude models to draft experiment code, check proof steps, critique drafts, and edit language.
The author checked every proof, ran all experiments on the Blackwell GPU, verified all reported numbers and text, and takes full responsibility for the content.

\bibliographystyle{IEEEtran}
{\footnotesize\bibliography{references}}

\end{document}